\documentclass[a4paper,11pt]{article}
\usepackage[T1]{fontenc}
\usepackage{lmodern}
\usepackage[USenglish]{babel}
\usepackage[margin=27mm]{geometry}
\usepackage{microtype}
\usepackage{amsmath,amssymb,amsthm}
\usepackage{enumerate}
\usepackage{aliascnt}
\usepackage[noend]{algpseudocode}
\usepackage{algorithm}
\algrenewcommand{\algorithmicrequire}{\textbf{Input:}}
\algrenewcommand{\algorithmicensure}{\textbf{Output:}}
\usepackage{booktabs}
\usepackage{array}
\usepackage{colortbl}
\usepackage{tikz}
\usetikzlibrary{arrows.meta,positioning,calc,decorations.pathreplacing}
\usepackage{flafter}
\usepackage[hidelinks]{hyperref}
\usepackage[capitalise,noabbrev]{cleveref}

\newtheorem{theorem}{Theorem}
\newaliascnt{lemma}{theorem}
\newtheorem{lemma}[lemma]{Lemma}
\aliascntresetthe{lemma}
\newaliascnt{corollary}{theorem}
\newtheorem{corollary}[corollary]{Corollary}
\aliascntresetthe{corollary}
\theoremstyle{definition}
\newaliascnt{definition}{theorem}
\newtheorem{definition}[definition]{Definition}
\aliascntresetthe{definition}
\newaliascnt{example}{theorem}
\newtheorem{example}[example]{Example}
\aliascntresetthe{example}
\theoremstyle{remark}
\newaliascnt{remark}{theorem}
\newtheorem{remark}[remark]{Remark}
\aliascntresetthe{remark}
\crefname{theorem}{Theorem}{Theorems}
\crefname{lemma}{Lemma}{Lemmas}
\crefname{corollary}{Corollary}{Corollaries}
\crefname{definition}{Definition}{Definitions}
\crefname{example}{Example}{Examples}
\crefname{remark}{Remark}{Remarks}
\hypersetup{
  pdftitle={Perfect Decompositions for Small-Space Parameterized Pattern Matching},
  pdfauthor={Ayumi Shinohara and Ryo Yoshinaka},
  pdfsubject={Parameterized pattern matching and small-space string algorithms},
  pdfkeywords={parameterized matching, small-space string matching, perfect decomposition}
}
\makeatletter
\providecommand{\theHALG@line}{}
\renewcommand{\theHALG@line}{\thealgorithm.\arabic{ALG@line}}
\makeatother
\crefname{algorithm}{Algorithm}{Algorithms}
\Crefname{algorithm}{Algorithm}{Algorithms}

\tikzset{
  paperbox/.style={draw,rounded corners=2pt,align=center,inner sep=5pt,font=\small},
  flow/.style={-{Latex[length=2mm]},thick},
  every picture/.style={line width=.5pt}
}

\newcommand{\Per}{\mathit{Periods}}
\newcommand{\per}{\mathit{period}}
\newcommand{\pmatch}{\equiv}

\newcommand{\Pa}{\Pi}
\newcommand{\pis}{\pi}
\newcommand{\patternString}{{P}}

\newcommand{\routinename}[1]{\ensuremath{\mathop{\text{\normalfont\scshape #1}}\nolimits}}
\newcommand{\PerfectDecompose}{\routinename{Perfect-Decompose}}
\newcommand{\PerfectMatch}{\routinename{Search}}

\title{Perfect Decompositions for Small-Space Parameterized Pattern Matching}
\author{Ayumi Shinohara\thanks{\href{mailto:ayumis@tohoku.ac.jp}{ayumis@tohoku.ac.jp}.}
\qquad Ryo Yoshinaka\thanks{\href{mailto:ryoshinaka@tohoku.ac.jp}{ryoshinaka@tohoku.ac.jp}.}\\[0.5em]
{\small Graduate School of Information Sciences, Tohoku University}\\
{\small Sendai, Japan}}
\date{}

\begin{document}
\maketitle

\begin{abstract}
Parameterized matching asks whether two strings are equal under a
bijective renaming of parameter symbols, with constant symbols fixed.
We give a deterministic algorithm that reports all parameterized
occurrences of a length-$m$ pattern in a length-$n$ text in $O(\pi n+m)$
time and $O(1+|\Pi|)$ extra words after one-time initialization of
parameter-indexed arrays. Here $\Pi$ is the parameter alphabet, and
$\pi$ is the maximum of one and the number of distinct parameters in
the pattern. The inputs are read-only and the output is streamed.
This removes the additive $O(\log m)$ workspace of the prefix-period
method of Ideguchi et al. (SPIRE 2023) while retaining its time bounds.

Our algorithm rests on a parameterized analogue of the Galil--Seiferas
perfect decomposition, constructible in $O(m)$ time in the same workspace.
The proof uses a next-distance encoding of periodic bi-infinite
completions to transfer classical periodicity and deletion arguments
to parameterized strings.
\end{abstract}

\section{Introduction}

Two code fragments can have the same structure even when their variable
names differ. Parameterized matching, introduced by
Baker~\cite{Baker96} (see the survey~\cite{MendivelsoTP20}),
formalizes this idea. Constants must agree literally, whereas parameter
names may be changed by a bijection. For example,
$\mathtt{AaBBaA}$ and $\mathtt{CaDDaC}$ match under
$\mathtt A\mapsto\mathtt C$ and $\mathtt B\mapsto\mathtt D$
(upper-case letters are parameters and lower-case letters constants),
whereas $\mathtt{AaB}$ and $\mathtt{CaC}$ do not, since two distinct
parameters cannot have the same image. For a pattern $P$ of length $m$
and a text $T$ of length $n$, the task is to report every position at
which $P$ parameterized-matches the corresponding length-$m$ text
substring.

For classical, non-parameterized strings, linear-time matching with
only a constant number of extra words has a long history
\cite{GalilS81,GalilS83,Crochemore88,CrochemoreP91,Crochemore92,CrochemoreR95,GasieniecPR95seq,GasieniecPR95zoom,Breslauer96,CrochemoreGR99,Rytter03,BreslauerGM13,KarkkainenKP13,BenKikiBBGGW14}.
See also the textbooks~\cite{CrochemoreR94,CrochemoreR02} and
surveys~\cite{CharrasL04,FaroL13}. These algorithms avoid storing the
full KMP failure table~\cite{KnuthMP77}. Some compute prefix periods on
demand, while others store them compactly.

Amir et al.~\cite{AmirFM94} give a parameterized KMP algorithm that uses
balanced trees to track previous occurrences of parameters. Its
comparison-model bound is $O(n\log\min(m,|\Pi|))$ for
$\min(m,|\Pi|)\ge 2$. In our model
(\cref{sec:prelim}), parameter-indexed arrays support those lookups
and updates in constant time, giving $O(n+m)$ time after one-time
array initialization. This implementation uses $O(m+|\Pi|)$ extra
words, including a $\Theta(m)$-word failure table.
Baker~\cite{Baker96} introduced the finite previous-distance encoding
and a linear-size indexing framework. Ideguchi et
al.~\cite{IdeguchiHYS23} later adapted the small-space method of Galil
and Seiferas~\cite{GalilS80}. By retaining a logarithmic list of prefix
periods, they obtained $O(\pi n+m)$ time and
$O(1+|\Pi|+\log m)$ extra words, where
$\pi=\max(1,|\Pi_P|)$; their pattern preprocessing takes $O(m)$ time.
We eliminate the logarithmic period state while preserving both their
$O(m)$ preprocessing time and $O(\pi n+m)$ total time
(\cref{tab:comparison}). Our matcher uses $O(1+|\Pi|)$ extra words,
which is a constant number whenever the parameter alphabet is fixed,
just as in the classical constant-space algorithms. This parallels the
classical passage from the logarithmic period list of Galil and
Seiferas~\cite{GalilS80} to their constant-space method~\cite{GalilS83}.
In the streaming model, Jalsenius et
al.~\cite{JalseniusPS13} give a randomized matcher with constant time per
text symbol and space roughly proportional to the alphabet size times
$\log m$; we consider deterministic algorithms with read-only random
access to the inputs.

\begin{table}[tbp]
\centering
\begin{tabular}{@{}llcc@{}}
\toprule
Result & Main technique & Time & Extra space\\
\midrule
Amir et al.~\cite{AmirFM94} & Parameterized KMP with arrays
  & $O(n+m)$ & $O(m+|\Pi|)$\\
Ideguchi et al.~\cite{IdeguchiHYS23} & Logarithmic prefix-period list
  & $O(\pi n+m)$ & $O(1+|\Pi|+\log m)$\\
\textbf{This paper} & $k$-perfect decomposition
  & $O(\pi n+m)$ & $O(1+|\Pi|)$\\
\bottomrule
\end{tabular}
\caption{Deterministic parameterized matching in the
parameter-indexed-array model of \cref{sec:prelim}. The first row gives
the bounds for an array implementation of the method of Amir et al.
Space is measured in words, and times exclude one-time array initialization.}
\label{tab:comparison}
\end{table}

The prefix-period viewpoint also connects to a line of work on
parameterized periodicity. Apostolico and
Giancarlo~\cite{ApostolicoG08} proved a Fine--Wilf-type lemma under a
commutativity assumption, Ideguchi et al.~\cite{IdeguchiHYS23} removed
that assumption, and Hamai et al.~\cite{HamaiTNIB24,HamaiNI26}
subsequently sharpened the length bound of the parameterized periodicity
lemma; the latter work proves it optimal.
Ideguchi~\cite{IdeguchiThesis} suggested further reducing the space for
stored prefix periods.

Our classical starting point is the $k$-perfect decomposition of
Crochemore and Rytter~\cite{CrochemoreR95}, which reformulates the
constant-space method of Galil and Seiferas~\cite{GalilS83}. It splits
the pattern as $P=uv$ so that the suffix $v$ has very few highly
repeating prefix (HRP) periods and the short left part $u$ is checked
only when $v$ occurs. Thus no complete failure table is needed.
We follow this search strategy; the main task is to justify the prefix
deletions that produce such a split for parameterized strings.

For ordinary strings, a periodic shift preserves symbols literally;
for parameterized strings, it may rename them. We must therefore
control how periods behave after successive prefix deletions. Moreover,
no fixed HRP threshold guarantees the factor-four separation used in
our construction for all parameter alphabets. The parameterized
Fine--Wilf results above relate periods within a sufficiently long
finite string. Our decomposition also needs guarantees about repeated
deletions and their independence from the continuation. We establish
these guarantees using completion codes.

Our key device is the next-distance code of a witness-induced
bi-infinite completion: each parameter occurrence is replaced by its
distance to the next equal occurrence. The code is an ordinary periodic
word even when the original blocks agree only up to renaming. We use the
bi-infinite completion to remove boundary effects and simplify period
propagation. In a finite previous-distance code, the first-occurrence
marker $0$ or $\infty$ can destroy this period
(\cref{sec:bi-infinite-completions}). With
$k=\pi+5$, our code yields a separation factor greater than four and
restores the classical one-period deletion argument. When $P$ contains
at most one parameter, $\pi=1$ and hence $k=6$. A p-match between two
substrings of $P$ is then an equality, because the sole occurring
parameter can only match itself within $P$. The period and HRP conditions
therefore give a classical $6$-perfect decomposition when that parameter
is treated as an ordinary symbol. In a text window matching a pattern
with one parameter, all positions of that parameter carry the same text
parameter, whose identity may vary between windows. With a parameter-free
pattern, the matcher specializes to the Galil--Seiferas suffix
search~\cite{GalilS83}.

\begin{theorem}[Main result]\label{thm:main}
Let $P$ and $T$ be read-only strings of lengths $m\ge1$ and $n\ge1$.
Put $\pi=\max(1,|\Pi_P|)$.
All parameterized occurrences of $P$ in $T$ can be streamed
deterministically in $O(\pi n+m)$ time using $O(1+|\Pi|)$ extra words,
after one-time initialization of parameter-indexed arrays. Constants are
tested only for equality. Including initialization, the time is
$O(\pi n+m+|\Pi|)$.
\end{theorem}

As in the classical method, the algorithm uses random access to the text.
At each read of position $j$, if $b$ is the furthest text position read
up to and including that read, then $0\le b-j<m$ (\cref{sec:matcher}).

\paragraph*{Main contributions.}
\begin{enumerate}
\item \emph{A parameterized perfect decomposition.}
      For $k=\pi+5$, we establish a split $P=uv$ in which $v$ has at
      most one $k$-HRP period, $|u|<\tfrac43\per(v)$, and
      $\Pi_v=\Pi_P$ (\cref{thm:gs-decomposition}). These conditions let us
      search $v$ with one stored period and its reach, pay for checks of
      $u$ using the gaps between occurrences of $v$, and use the same
      renaming on both parts.
\item \emph{Completion codes for parameterized periods.}
      For a completion built from a minimum parameterized period, we
      prove that its next-distance code has the same minimum ordinary
      period. Agreement of codes away from finite boundaries yields
      completion stability and separation of HRP periods. These
      properties extend the one-period deletion argument of Galil and
      Seiferas~\cite{GalilS83} to parameterized strings, including a
      deletion bound independent of the actual continuation
      (\cref{lem:gs-delete}). The code is used only in the proof.
\item \emph{Linear-time construction and small-space matching.}
      We construct the decomposition in $O(m)$ time and
      $O(1+|\Pi|)$ extra words after one-time array initialization.
      We adapt known prefix-period searches~\cite{GalilS83,IdeguchiHYS23}
      to each deletion phase, finding only the first one or two periods
      needed and recording first positions only as they are visited.
      Combining the decomposition with the extension test
      of~\cite{IdeguchiHYS23} gives $O(\pi n+m)$-time matching in the
      same workspace (\cref{thm:gs-matching}), eliminating the stored
      period list.
\end{enumerate}

\paragraph*{Organization.}
\Cref{sec:prelim} gives the model and matching primitives, including
their implementation contracts. \Cref{sec:decomposition} states the
perfect-decomposition theorem, and \cref{sec:matcher} derives and
analyzes the matcher from that contract. The structural and algorithmic
proofs then follow: \cref{sec:bi-infinite-completions} develops the
completion-code tools, and \cref{sec:existence} proves the decomposition
theorem with full construction details. \Cref{sec:conclusion} discusses
open problems. \Cref{app:fixed-threshold} explains why a fixed HRP
threshold cannot guarantee factor-four separation.

\section{Model and matching primitives}\label{sec:prelim}

Let $\Sigma$ and $\Pi$ be disjoint finite alphabets of constants and
parameters; a word over $\Sigma\cup\Pi$ is a \emph{p-string}. The pattern
$P$ and text $T$ are read-only arrays of lengths
$m\ge1$ and $n\ge1$. Every symbol carries a type bit. Parameters are
indices in $[0,|\Pi|)$; constants support constant-time equality tests,
but neither ordering nor table indexing. We use a word-RAM with
$\Omega(\log(n+m+|\Pi|+2))$-bit words. Workspace excludes streamed
output. Parameter-indexed arrays are initialized once; subsequent logical
resets take time proportional to the entries touched since the previous
reset (\cref{app:array-resets}).

Positions are zero-based, and $w[i:j]$ denotes the substring beginning at
$i$ and ending just before $j$. An omitted left or right endpoint means
$0$ or $|w|$, respectively. Substrings are represented by views that
store only a reference and range bounds; their contents are never copied.
For a word $w$, let $\Pi_w$ be its set of occurring
parameters and put $\pi=\max(1,|\Pi_P|)$ and $k=\pi+5$. Both values stay
fixed throughout: when a lemma concerns another word $w$, such as a
suffix of $P$, it assumes $|\Pi_w|\le\pi$ and uses the same $k$.

We denote the set of permutations of $\Pi$ by $S_\Pi$. As in
\cite{IdeguchiHYS23}, we extend every $f\in S_\Pi$ to a length-preserving
morphism on p-strings: it fixes each constant $c\in\Sigma$ by setting
$f(c)=c$ and renames each parameter $\alpha\in\Pi$ as $f(\alpha)$.

\begin{definition}[Parameterized match~\cite{Baker96}]\label{def:pmatch}
Two p-strings $x,y\in(\Sigma\cup\Pi)^*$ \emph{parameterized-match}, or \emph{p-match},
if there exists $f\in S_\Pi$ such that $f(x)=y$. We write $x\equiv y$.
\end{definition}

An injective renaming of the parameters in $x$ is enough, since it
extends to a permutation of $\Pi$. For example, with
$\Sigma=\{\mathtt a\}$ and $\Pi=\{\mathtt A,\mathtt B,\mathtt C\}$,
$\mathtt{ABaCBCa}\equiv\mathtt{BCaACAa}$ under the cyclic permutation
$\mathtt A\mapsto\mathtt B\mapsto\mathtt C\mapsto\mathtt A$.

\begin{definition}[Parameterized period~\cite{ApostolicoG08}]\label{def:period}
For $w\in(\Sigma\cup\Pi)^+$ and $1\le p\le|w|$, $p$ is a
\emph{period} of $w$
if $w[0:|w|-p]\equiv w[p:|w|]$. A permutation $f$ with
$f(w[0:|w|-p])=w[p:|w|]$ is a \emph{witness} for $p$. Let $\Per(w)$ be
the set of periods and let $\per(w)=\min\Per(w)$.
\end{definition}

If $p\in\Per(w)$, then $p\in\Per(x)$ for every substring $x$ of $w$
with $|x|\ge p$. Positive multiples of $p$ are
periods as long as they do not exceed $|w|$.

The period in \cref{def:period} is the \emph{border-based} period of Matsuoka et
al.~\cite{MatsuokaAIBT16}; their weaker notions do not in general give
the valid overlap shift or the single global witness used below.

The scans below repeatedly extend a known prefix p-match by one symbol.
Following Ideguchi et al.~\cite{IdeguchiHYS23}, we perform each extension
in constant time using two parameter-indexed arrays: $F[\alpha]$, the
first position of each parameter $\alpha$ in the pattern-side word, and
$\mathit{cnt}[\alpha]$, its number of occurrences in the current
text-side window (\cref{lem:extend} in \cref{app:extend-proof}).

The following shift rule is the only KMP-like fact needed later.

\begin{lemma}[Safe shifts and valid overlaps]\label{lem:shifts}
Let $x,Z\in(\Sigma\cup\Pi)^+$, with $1\le l\le |x|$ and
$0\le a\le |Z|-l$, and suppose
$x[0:l]\equiv Z[a:a+l]$. If $p\in\Per(x[0:l])$, then
$x[0:l-p]\equiv Z[a+p:a+l]$. If $0<d<l$ and
$d<\per(x[0:l])$, then
$x[0:l-d]\not\equiv Z[a+d:a+l]$; hence an occurrence of $x$ starting at
$a+d$ cannot match through the current frontier $a+l$.
\end{lemma}
\begin{proof}
Compose the period witness from $x[0:l-p]$ to $x[p:l]$ with the current
match witness to obtain the valid overlap. Conversely, consider any
$0<d<l$ for which $x[0:l-d]\equiv Z[a+d:a+l]$. Composing a witness for
this overlap with the inverse of the current match witness gives
$x[0:l-d]\equiv x[d:l]$. Thus $d\in\Per(x[0:l])$, and hence
$d\ge\per(x[0:l])$. No $d<\per(x[0:l])$ can therefore give such an
overlap.
\end{proof}

We also use the following coverage property of parameterized periods.
It is a special case of the periodicity tools of Ideguchi et
al.~\cite{IdeguchiHYS23}.

\begin{lemma}[Parameter coverage~\cite{IdeguchiHYS23}]\label{lem:L31}
Let $w\in(\Sigma\cup\Pi)^+$. For every substring $y$ of $w$,
$|y|\ge\per(w)|\Pi_w|$ implies $\Pi_y=\Pi_w$.
\end{lemma}

\subsection{The constant-time extension test}
\label{app:extend-proof}
\label{app:tools}

We recall the constant-time extension test of~\cite{IdeguchiHYS23}.

\begin{lemma}[Extending a prefix p-match]\label{lem:extend}
Suppose $w[0:l]\equiv z[a:a+l]$. For each parameter $\alpha$, let
$F[\alpha]$ give its first position in $w$ whenever $\alpha$ occurs in
$w[0:l+1]$, and let $\mathit{cnt}[\alpha]$
count its occurrences in $z[a:a+l]$. Put $\sigma=w[l]$ and
$\tau=z[a+l]$. Then
$w[0:l+1]\equiv z[a:a+l+1]$ if and only if one of the following holds:
\begin{enumerate}[(i)]
\item $\sigma\in\Sigma$ and $\tau=\sigma$;
\item $\sigma\in\Pi$, $F[\sigma]<l$, and $\tau=z[a+F[\sigma]]$;
\item $\sigma\in\Pi$, $F[\sigma]=l$, $\tau\in\Pi$, and $\mathit{cnt}[\tau]=0$.
\end{enumerate}
\end{lemma}

\begin{proof}
A constant can only match itself. If a parameter $\sigma$ has appeared, the existing
witness fixes its image, which is the symbol aligned with $F[\sigma]$. If it
has not appeared, injectivity requires a parameter image unused in the
current target window; any such choice extends the current partial map.
These conditions are also sufficient, and a partial injection extends to
a bijection of the finite parameter universe.
\end{proof}

The arrays $F$ and $\mathit{cnt}$ make this an $O(1)$-time test. After a
successful extension, increment the appended parameter's count; when
shifting the window, decrement each removed parameter. Removing a window
prefix therefore takes constant time per removed symbol.

Our construction applies this test to changing source views and may
return after reading only a short prefix. We therefore build first
positions lazily during a self-scan. Initialize $F$ as logically unset.
Before the test at pattern-side
position $l$, if $w[l]\in\Pi$ and $F[w[l]]=\bot$, set $F[w[l]]=l$.
This is the true first position: reaching $l$ requires earlier visits
to all pattern-side positions $0,\ldots,l-1$, since successful
extensions increase $l$ by one and shifts only decrease it.
Keep $F$ across candidate shifts in the same word. Only the window
counts lose the removed target symbols; first-position records do not.
When the source view changes, reset $F$ logically and build it lazily
again. No initialization pass over an unread suffix is needed.

\subsection{Logical resets of parameter-indexed arrays}\label{app:array-resets}

We use a standard implementation of logical resets to avoid an
$O(|\Pi|)$ initialization at every call. This is separate from the lazy
construction of $F$, which avoids an initial scan of the source word.

For every logical array, keep a Boolean used flag for each parameter and
a list of indices touched since the last reset. On first access, append
the index and set its flag. A reset visits only the listed indices,
clears their values and flags, and empties the list. Its cost is charged
to the preceding first accesses. A fixed constant number of data arrays,
flag arrays, and touched-index lists therefore occupies $O(1+|\Pi|)$
words and is initialized only once.

\section{Parameterized \texorpdfstring{$k$}{k}-perfect decompositions}\label{sec:decomposition}
\label{sec:perfect}

We use the prefix-period notion of~\cite{IdeguchiHYS23}, with the
larger threshold $k=\pi+5$ and the $k$-HRP terminology
of~\cite{CrochemoreR95}.

\begin{definition}[$k$-HRP period and $k$-simplicity]\label{def:hrp}
For $w\in(\Sigma\cup\Pi)^+$ and the fixed value $k=\pi+5$, an integer
$p>0$ is a \emph{$k$-HRP period} if $p=\per(w[0:kp])$ and
$|w|\ge kp$.
HRP abbreviates \emph{highly repeating prefix}. Let
$\mathcal H_k(w)$ denote all such periods. We say that $w$ is
\emph{$k$-simple} if $|\mathcal H_k(w)|\le1$.
\end{definition}

\begin{figure}[tbp]
\centering
\begin{tikzpicture}[
    x=0.48cm,y=0.82cm,
    character/.style={font=\small\ttfamily}
  ]
  \fill[blue!10] (0,-0.30) rectangle (3,0.30);
  \fill[gray!15] (3,-0.30) rectangle (6,0.30);
  \fill[blue!10] (6,-0.30) rectangle (9,0.30);
  \fill[gray!15] (9,-0.30) rectangle (12,0.30);
  \fill[blue!10] (12,-0.30) rectangle (15,0.30);
  \fill[gray!15] (15,-0.30) rectangle (18,0.30);
  \fill[blue!10] (18,-0.30) rectangle (21,0.30);
  \draw (0,-0.30) rectangle (21,0.30);
  \foreach \x in {3,6,9,12,15,18}
    \draw (\x,-0.30)--(\x,0.30);
  \foreach \x/\ch in {
      0.5/A,1.5/a,2.5/B,3.5/B,4.5/a,5.5/A,
      6.5/A,7.5/a,8.5/B,9.5/B,10.5/a,11.5/A,
      12.5/A,13.5/a,14.5/B,15.5/B,16.5/a,17.5/A,
      18.5/A,19.5/a,20.5/B}
    \node[character] at (\x,0) {\ch};
  \node[anchor=east] at (-0.35,0) {$w$};

  \fill[blue!10] (3,-1.15) rectangle (6,-0.55);
  \fill[gray!15] (6,-1.15) rectangle (9,-0.55);
  \fill[blue!10] (9,-1.15) rectangle (12,-0.55);
  \fill[gray!15] (12,-1.15) rectangle (15,-0.55);
  \fill[blue!10] (15,-1.15) rectangle (18,-0.55);
  \fill[gray!15] (18,-1.15) rectangle (21,-0.55);
  \fill[blue!10] (21,-1.15) rectangle (24,-0.55);
  \draw (3,-1.15) rectangle (24,-0.55);
  \foreach \x in {6,9,12,15,18,21}
    \draw (\x,-1.15)--(\x,-0.55);
  \foreach \x/\ch in {
      3.5/A,4.5/a,5.5/B,6.5/B,7.5/a,8.5/A,
      9.5/A,10.5/a,11.5/B,12.5/B,13.5/a,14.5/A,
      15.5/A,16.5/a,17.5/B,18.5/B,19.5/a,20.5/A,
      21.5/A,22.5/a,23.5/B}
    \node[character] at (\x,-0.85) {\ch};
  \node[anchor=east] at (2.65,-0.85) {$w$};

  \node[font=\small] at (12,-1.62)
    {on the overlap:\quad $w[3:21]=f(w[0:18])$ for
     $f(\mathtt A)=\mathtt B$, $f(\mathtt B)=\mathtt A$, and
     $f(\mathtt a)=\mathtt a$};
  \node[font=\small] at (12,-2.17)
    {$k=\pi+5=|\{\mathtt A,\mathtt B\}|+5=7$,\quad
     $p=\per(w)=3$,\quad $kp=21$};
\end{tikzpicture}
\caption{The period-$3$ alignment in \cref{ex:hrp}. The lower copy of
$w$ is shifted three positions to the right. In the overlap, each
letter in the upper copy is the image under $f$ of the letter directly
below it, so $3\in\Per(w)$. The only smaller positive candidates fail:
$1\notin\Per(w)$ because $w[0]=\mathtt A$ meets $w[1]=\mathtt a$, and
$2\notin\Per(w)$ because $w[1]=\mathtt a$ meets $w[3]=\mathtt B$.
Hence $\per(w)=3$.}
\label{fig:parameterized-hrp}
\end{figure}
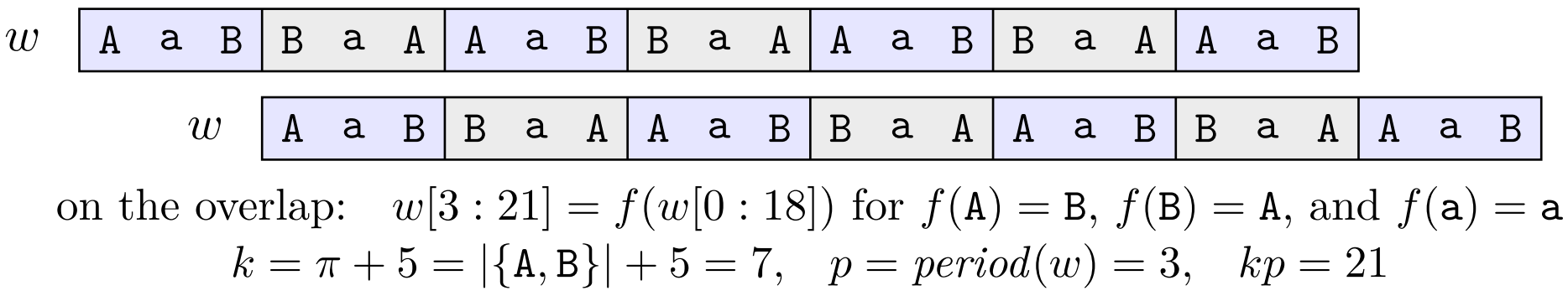

\begin{example}[A parameterized $k$-HRP period]\label{ex:hrp}
Let $w=(\mathtt{AaBBaA})^3\mathtt{AaB}$. It contains two parameters, so
$k=7$. As illustrated in \cref{fig:parameterized-hrp}, $\per(w)=3$.
Since $|w|=21=7\cdot3$, we have $\mathcal H_7(w)=\{3\}$, so $w$ is
$7$-simple, although it also has periods $6,9,\ldots,21$. Its
length-three blocks alternate under the transposition
$\mathtt A\leftrightarrow\mathtt B$.
\end{example}

If the equality $p=\per(w[0:kp])$ in \cref{def:hrp} were weakened to
$p\in\Per(w[0:kp])$, then for $w=\mathtt A^N$ every
$p\le\lfloor N/k\rfloor$, including consecutive values, would qualify
and violate the multiplicative separation of \cref{thm:hrp-separation},
which our decomposition algorithm relies on; under \cref{def:hrp}, only
$p=1$ qualifies.

For $w\in\Sigma^+$, \cref{def:hrp} coincides with the classical notion of
Crochemore and Rytter~\cite{CrochemoreR95}: $w[0:p]$ is primitive and
$(w[0:p])^k$ is a prefix of $w$ (by the Fine--Wilf
theorem~\cite{FineW65}, a smaller period of $w[0:kp]$ would make
$w[0:p]$ a proper power). Then $\pi=1$ and $k=6$, and our separation
factor four (\cref{thm:hrp-separation}) is weaker than the classical
$k-1=5$. However, primitivity alone does not capture parameterized repetitions:
in \cref{ex:hrp} the blocks $\mathtt{AaB}$ and $\mathtt{BaA}$ differ,
yet they form a period-$3$ prefix.

\begin{definition}[Reach~\cite{IdeguchiHYS23}]\label{def:reach}
For $w\in(\Sigma\cup\Pi)^+$ and every integer $1\le p\le |w|$, define
the \emph{reach} of $p$ in $w$ by
\[
 R_w(p)=\max\{L:p\le L\le|w|,\ p\in\Per(w[0:L])\}.
\]
\end{definition}

If $p\in\Per(w[0:L'])$, then $p\in\Per(w[0:L])$ for every $L$ with
$p\le L\le L'$. Hence $p\in\Per(w[0:L])$ if and only if
$p\le L\le R_w(p)$.

\begin{figure}[tbp]
\centering
\begin{tikzpicture}[
    x=0.29cm,y=0.62cm,
    character/.style={font=\scriptsize\ttfamily}
  ]
  \foreach \block in {0,...,5} {
    \pgfmathtruncatemacro{\start}{7*\block}
    \pgfmathtruncatemacro{\bpos}{\start+6}
    \fill[blue!10] (\start,-0.30) rectangle (\start+6,0.30);
    \fill[gray!20] (\start+6,-0.30) rectangle (\start+7,0.30);
    \draw (\start,-0.30) rectangle (\start+7,0.30);
    \foreach \j in {1,...,6}
      \draw (\start+\j,-0.30)--(\start+\j,0.30);
    \foreach \j in {0,...,5}
      \node[character] at (\start+\j+0.5,0) {A};
    \node[character] at (\bpos+0.5,0) {b};
  }
  \fill[orange!25] (0,-0.30) rectangle (1,0.30);
  \draw (0,-0.30) rectangle (1,0.30);
  \node[character] at (0.5,0) {A};
  \draw[red!70!black,very thick] (6,-0.30) rectangle (7,0.30);
  \node[anchor=east] at (-0.55,0) {$P$};

  \draw[very thick,orange!90!black] (0,0.64)--(1,0.64);
  \draw[very thick,black!65] (1,0.64)--(42,0.64);
  \draw[thick,orange!90!black] (0,0.32)--(0,0.80);
  \draw[thick] (1,0.32)--(1,0.80);
  \draw[thick,black!65] (42,0.32)--(42,0.80);
  \node[font=\footnotesize,anchor=east,text=orange!90!black] at (-0.1,0.64) {$u$};
  \node[font=\footnotesize,fill=white,inner sep=1pt] at (21.5,0.64) {$v=P[1:]$};

  \foreach \x/\lab in {0/0,6/6,7/7,14/14,21/21,28/28,35/35,42/42}
    \node[font=\scriptsize,anchor=north,inner sep=1.5pt] at (\x,-0.34) {$\lab$};

  \draw[thick,blue!65!black] (0,-1.00)--(6,-1.00);
  \draw[thick,blue!65!black] (0,-0.90)--(0,-1.10);
  \draw[thick,blue!65!black] (6,-0.90)--(6,-1.10);
  \node[font=\small,anchor=west] at (6.4,-1.00) {$p=1$: $R_P(1)=6$};
  \draw[thick,green!45!black] (0,-1.47)--(42,-1.47);
  \draw[thick,green!45!black] (0,-1.37)--(0,-1.57);
  \draw[thick,green!45!black] (42,-1.37)--(42,-1.57);
  \node[font=\small,fill=white,inner sep=1.5pt] at (21,-1.47)
    {$p=7$: $R_P(7)=42$};
\end{tikzpicture}
\caption{The two reaches in \cref{ex:two-hrp}. Period $1$ governs
exactly the initial run $P[0:6]=\mathtt A^6$ and fails when the first
constant $\mathtt b$ is appended. Period $7$ aligns the six identical
blocks $\mathtt{AAAAAAb}$ and therefore reaches the end of $P$.
The upper bars show the parameterized $6$-perfect decomposition $P=uv$
from \cref{ex:perfect-decomposition}, where
$u=P[0:1]=\mathtt A$ and $v=P[1:]$.}
\label{fig:two-reaches}
\end{figure}
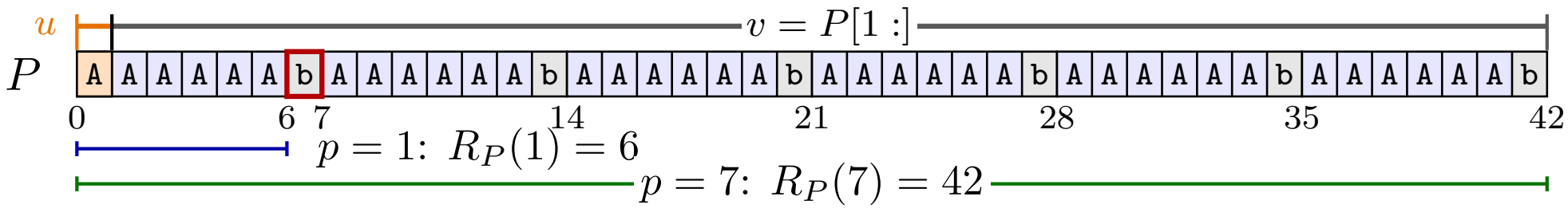

\begin{example}[Two $k$-HRP periods and their reaches]\label{ex:two-hrp}
Let $P=(\mathtt{AAAAAAb})^6$. Here $\pi=|\{\mathtt A\}|=1$,
$k=\pi+5=6$, and $|P|=42$.
We have $\per(\mathtt A^6)=1$ and $\per(P)=7$. Consequently
$\mathcal H_6(P)=\{1,7\}$, $R_P(1)=6$, and $R_P(7)=42$.
The two reaches are illustrated in \cref{fig:two-reaches}.
\end{example}

This example shows why we decompose the pattern before the text scan:
no single stored prefix period describes all relevant prefixes of $P$.
Period $1$ governs the short prefixes only through reach $6$, whereas
period $7$ governs the full pattern. Retaining $1$ beyond its reach
would be incorrect, while retaining only $7$ would lose the period
information of the short prefixes. The decomposition removes this
conflict before the text scan begins.

\begin{definition}[Parameterized $k$-perfect decomposition]\label{def:perfect}
A split $P=uv$ is a \emph{parameterized $k$-perfect decomposition} if
$v$ is $k$-simple and $|u|<2\cdot\per(v)$.
\end{definition}

We construct a $k$-perfect decomposition with the stronger bound
$|u|<\tfrac43\per(v)$ and full parameter coverage $\Pi_v=\Pi_P$.

\begin{theorem}[Perfect decomposition]\label{thm:gs-decomposition}
For every $P\in(\Sigma\cup\Pi)^+$, let
$\pi=\max(1,|\Pi_P|)$ and $k=\pi+5$. A split $P=uv$ can be constructed
such that
\[
 v\text{ is $k$-simple},\qquad
 |u|<\tfrac43\per(v),\qquad
 \Pi_v=\Pi_P.
\]
If $\mathcal H_k(v)=\{p_1\}$, then also $|u|<\tfrac43p_1$.
The construction also returns the unique $k$-HRP period of $v$ and its
reach when one exists, or reports that none exists. It runs in $O(|P|)$
time using $O(1+|\Pi|)$ extra words after one-time array initialization.
\end{theorem}
\noindent\Cref{sec:existence} presents \PerfectDecompose{} and proves
this theorem, using the periodicity tools of \cref{sec:bi-infinite-completions}.

\begin{figure}[tbp]
\centering
\begin{tikzpicture}[
    part/.style={draw,minimum height=0.48cm,inner sep=1.5pt},
    note/.style={font=\small,inner sep=1pt}
  ]
  \node[part,fill=orange!20,minimum width=2.4cm] (u) {$u$};
  \node[part,fill=blue!10,minimum width=10.2cm,anchor=west] (v) at (u.east) {$v$};
  \node[anchor=east] at ([xshift=-0.18cm]u.west) {$P$};
  \foreach \i in {0,...,4}
    \draw[blue!60!black] ([xshift=\i*1.9cm,yshift=1pt]v.north west)
      arc[start angle=180,end angle=0,x radius=0.95cm,y radius=0.2cm];
  \draw[blue!60!black,dashed] ([xshift=9.5cm,yshift=1pt]v.north west)
    arc[start angle=180,end angle=105.3,x radius=0.95cm,y radius=0.2cm];
  \node[font=\footnotesize,anchor=south,inner sep=1pt,text=blue!60!black]
    at ([xshift=0.95cm,yshift=0.24cm]v.north west) {$\per(v)$};
  \node[note,anchor=north west] at ([yshift=-3pt]u.south west)
    {\begin{tabular}{@{}l@{\ }l@{}}
     (2) & check $u$ only when $v$ occurs\\
         & $|u|<\tfrac43\per(v)$
     \end{tabular}};
  \node[note,anchor=north east] at ([yshift=-3pt]v.south east)
    {\begin{tabular}{@{}l@{\ }l@{}}
     (1) & search $v$ with one stored period\\
         & at most one $k$-HRP period;\ \ $\Pi_v=\Pi_P$
     \end{tabular}};
\end{tikzpicture}
\caption{The decomposition separates a $k$-simple searchable suffix $v$
from a short left part $u$. A match of $v$ fixes the renaming of every
parameter because $\Pi_v=\Pi_P$.}
\label{fig:decomposition}
\end{figure}
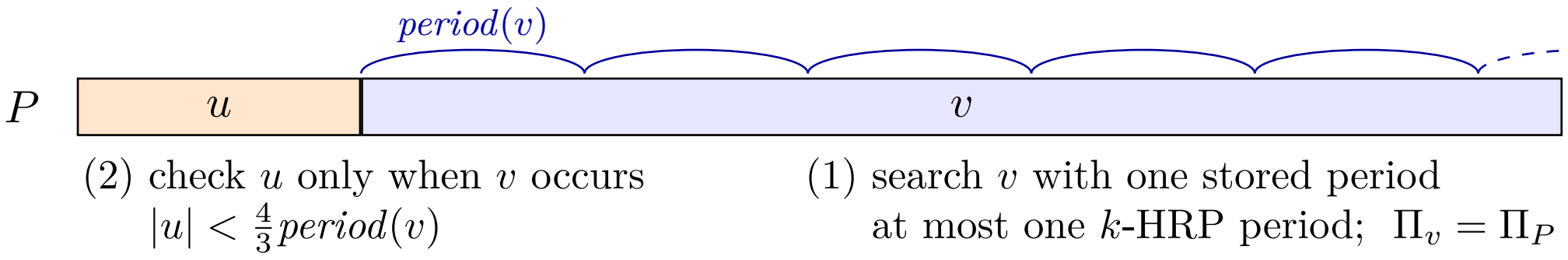

The three conditions in \cref{thm:gs-decomposition} play distinct roles
in the matching algorithm (\cref{fig:decomposition}). First, because
$v$ is $k$-simple, the search for $v$ stores at most one $k$-HRP period
and its reach. Second, the bound on
$|u|$ makes direct checks of the left part affordable: occurrences of
$v$ are separated by at least $\per(v)$, so their spacing pays for the
checks of $u$. Without this bound, even for ordinary strings the split
$u=\mathtt a^h\mathtt b\,\mathtt a^h$, $v=\mathtt a$ of
$P=\mathtt a^h\mathtt b\,\mathtt a^{h+1}$ costs $\Theta(nm)$ on
$T=\mathtt a^n$: $v$ occurs everywhere, and each check of $u$ reads at
least $h+1=m/2$ symbols in either direction.

Third, $\Pi_v=\Pi_P$ makes the suffix match determine the renaming
needed on the left. Without it, splitting $\mathtt{AB}$ as
$\mathtt A\mid\mathtt B$ would let a suffix match against $\mathtt C$
leave the image of $\mathtt A$ unknown: the same suffix occurs in both
$\mathtt{DC}$ and $\mathtt{CC}$, although only the former p-matches
$\mathtt{AB}$. Full parameter coverage makes the left check use the
same bijection as the suffix match.

\begin{example}[A nontrivial perfect decomposition]\label{ex:perfect-decomposition}
For the p-string in \cref{ex:two-hrp}, the construction of
\cref{sec:existence} finds the two $6$-HRP periods $p_1=1$ and $p_2=7$.
Since the prefix $\mathtt A^6$ makes $1$ eligible, it deletes one symbol
from the front (\cref{sec:delete-shorter-hrp}); the remaining suffix begins
with $\mathtt A^5\mathtt b$ and has no $6$-HRP period below $7$. The
construction therefore returns $u=\mathtt A$ and $v=P[1:]$
(\cref{fig:two-reaches}).
To check that $v$ is $6$-simple, note that period $1$ fails at the final
$\mathtt b$ of $v[0:6]$. For $2\le q<7$,
this symbol at position $5$ aligns in $v[0:6q]$ with the parameter at
position $5+q$, so $q$ is not a $6$-HRP period, and $q\ge7$ would need
$6q\le|v|=41$. Hence $\mathcal H_6(v)=\emptyset$, and the search of $v$
uses only restarts: $\per(v)=7$ remains, but it is no longer a $6$-HRP
period. Moreover,
$|u|=1<\tfrac43\per(v)=\tfrac{28}{3}$ and $\Pi_v=\Pi_P=\{\mathtt A\}$.
Thus the returned split $P=uv$ is a parameterized $6$-perfect decomposition.
\end{example}

\section{Matching from the decomposition}\label{sec:matcher}

\subsection{Period queries on the suffix}

Let $P=uv$ be the decomposition of \cref{thm:gs-decomposition}, put
$s=|u|$, and let $(p_1,R)$ be the pair consisting of the possible
$k$-HRP period $p_1$ of $v$ and its reach $R=R_v(p_1)$; we write
$p_1=\bot$ if $\mathcal H_k(v)=\emptyset$. The next lemma is the entire period oracle needed while
searching the suffix.

\begin{lemma}[Queries on a $k$-simple suffix]\label{lem:gs-query}
Suppose $v$ is $k$-simple and its possible $k$-HRP period is stored as
$(p_1,R)$ when present. For $1\le l\le|v|$,
\begin{equation}\label{eq:simple-query}
 \begin{cases}
  \per(v[0:l])=p_1,
    & \text{if }p_1\ne\bot\text{ and }kp_1\le l\le R,\\
  \per(v[0:l])>l/k,
    & \text{otherwise}.
 \end{cases}
\end{equation}
\end{lemma}
\begin{proof}
Put $r=\per(v[0:l])$. Suppose first that $p_1\ne\bot$ and
$kp_1\le l\le R$. Then $p_1\in\Per(v[0:l])$, so $r\le p_1$.
Moreover, $r$ restricts to a period of $v[0:kp_1]$, and hence
$p_1=\per(v[0:kp_1])\le r$. Thus $r=p_1$.

It remains to show that $r\le l/k$ implies the first case above. By
\cref{cor:hrp-fixed-witness}, proved independently in
\cref{sec:bi-infinite-completions}, the inequality $r\le l/k$ gives
$r\in\mathcal H_k(v)$. Thus $r$ is the unique stored value $p_1$;
in particular, $p_1\ne\bot$. We also have $kp_1\le l$, and the
definition of reach gives $l\le R$. Hence the first case holds whenever
$r\le l/k$. Outside that case, therefore, $r>l/k$.
\end{proof}

\subsection{The suffix scan and anchored left check}

Suppose $v[0:l]\equiv T[a:a+l]$. For $l\ge1$,
formula~\eqref{eq:simple-query} gives two cases. If $p_1\ne\bot$ and
$kp_1\le l\le R$, shift by $p_1$ and retain the valid overlap of length
$l-p_1$; otherwise $\per(v[0:l])>l/k$, so \cref{lem:shifts} permits a shift of
$\lfloor l/k\rfloor+1$ and a restart. For $l=0$ use a unit shift.

\begin{example}[An execution of the suffix scan]
\label{ex:period-reach-scan}
Let $P=\mathtt A^6\mathtt b$, so $\pi=1$ and $k=6$. The pattern has the
single $k$-HRP period $1$, hence $u$ is empty, $v=P$, $p_1=1$, and
$R=6$. On $T=\mathtt C^8\mathtt b$, the scan of
\cref{alg:match-main} proceeds as follows.
\begin{center}
\small
\begin{tabular}{@{}cccl@{}}
\toprule
start $a$ & kept $l$ & final $l$ & action\\
\midrule
$0$ & $0$ & $6$ & $\mathtt b$ meets $T[6]=\mathtt C$; $kp_1\le6\le R$: shift by $1$, keep $5$\\
$1$ & $5$ & $6$ & $\mathtt b$ meets $T[7]=\mathtt C$; shift by $1$, keep $5$\\
$2$ & $5$ & $7$ & report $2$; $l=7>R$: restart with shift $\lfloor7/6\rfloor+1=2$\\
\bottomrule
\end{tabular}
\end{center}
The scan stops at $a=4$, since $a+|v|>9$, after $11$ extension tests;
no text position is compared more than twice. If we instead restart after
every mismatch using unit shifts, then for $v=\mathtt A^e\mathtt b$
and $T=\mathtt C^n$ with $e\ge1$, we retest $e+1$ symbols at each of
the $n-e$ starts, for $\Theta(en)$ time when $n\ge2(e+1)$.
(The restart is safe only in the second case
of~\eqref{eq:simple-query}: for $P=\mathtt A^{12}\mathtt b$ and
$T=\mathtt C^{13}\mathtt b$, restarting at the first mismatch would
shift by $3$ and skip the occurrence at position~$1$.) Without the reach,
the shift by $1$ after the complete match would keep
$\mathtt C^5\mathtt b$ against $\mathtt A^6$, which is not a p-match.
\end{example}

When all of $v$ matches, its witness determines the image of every
parameter of $P$, because $\Pi_v=\Pi_P$. The extension test already
keeps the first position $F[\alpha]$ of each parameter $\alpha$ in $v$
(\cref{lem:extend}). To check a parameter
$u[i]=\alpha$, compare $T[a-s+i]$ with
$T[a+F[\alpha]]$ in the matched copy of $v$. For a constant
$u[i]$, compare $T[a-s+i]$ with $u[i]$ literally. This
\emph{anchored left check} uses the same bijection as the suffix match.
Testing $u$ and $v$ independently would be wrong:
$\mathtt A\equiv\mathtt C$ and $\mathtt{BA}\equiv\mathtt{DE}$ do not
imply $\mathtt{ABA}\equiv\mathtt{CDE}$.

\begin{algorithm}[tbp]
\caption{\PerfectMatch$(P,T)$: parameterized matching from a $k$-perfect decomposition}
\label{alg:match-main}
\begin{algorithmic}[1]
\Require Read-only pattern $P$ and text $T$, with $m=|P|\ge1$ and $n=|T|$.
\Ensure Stream all $0\le i\le n-m$ such that $P\equiv T[i:i+m]$.
\State $(s,k,p_1,R)\gets\Call{Perfect-Decompose}{P}$
\State $v\gets\operatorname{view}(P[s:])$ \Comment{reference and range bounds only; no copying}
\State compute first positions $F$ in $v$; initialize the logical window-count array $\mathit{cnt}$
\State $a\gets s$; $l\gets0$
\While{$a+|v|\le n$}
 \While{$l<|v|$ and the constant-time extension test succeeds} \Comment{\cref{app:extend-proof}}
  \State insert $T[a+l]$ into $\mathit{cnt}$; $l\gets l+1$
 \EndWhile
 \If{$l=|v|$ and the anchored check of $P[0:s]$ succeeds}
  \State \textbf{report} $a-s$
 \EndIf
 \If{$p_1\ne\bot$ and $kp_1\le l\le R$}
  \State remove $T[a:a+p_1]$ from $\mathit{cnt}$; $(a,l)\gets(a+p_1,l-p_1)$
 \Else
  \State remove $T[a:a+l]$ from $\mathit{cnt}$; $(a,l)\gets(a+\lfloor l/k\rfloor+1,0)$
 \EndIf
\EndWhile
\end{algorithmic}
\end{algorithm}

\subsection{Correctness and complexity}\label{app:matching-proof}

\begin{theorem}[Parameterized perfect-decomposition matching]\label{thm:gs-matching}
For every read-only pattern $P\in(\Sigma\cup\Pi)^+$ of length $m$ and
read-only text $T\in(\Sigma\cup\Pi)^+$ of length $n$, put
$\pi=\max(1,|\Pi_P|)$.
\PerfectMatch{} reports all parameterized occurrences of $P$ in
$T$ in $O(\pi n+m)$ time and
$O(1+|\Pi|)$ extra words after one-time array initialization. Pattern
preprocessing takes $O(m)$ time.
\end{theorem}

\begin{proof}
\noindent\emph{Correctness.}
By \cref{lem:shifts} and formula~\eqref{eq:simple-query}, a retained overlap is
valid and a restart skips no occurrence of $v$. Starting at $a=s$
considers exactly the nonnegative full-pattern starts $a-s$. For
completeness, an occurrence of $P$ beginning at $i$ contains an
occurrence of $v$ at $a=i+s$, which the suffix scan reaches; its witness
also makes the anchored left check succeed on $u$. For soundness, when
the algorithm reports $a-s$, the suffix witness matches $v$, and the
anchored left check verifies that the same bijection also matches $u$.
Thus the algorithm reports exactly the occurrences of $P$.

\noindent\emph{Time.}
The potential $\Phi=(k+1)a+l$ increases by one with every successful
extension. A shift by $p_1$ increases it by $kp_1$, and a restart from
length $l$ increases it by
$(k+1)(\lfloor l/k\rfloor+1)-l>0$. Each failed extension is followed by
a shift, and $\Phi\le(k+1)n+|v|$ while the scan is active. Insertions pay for later
removals, so the suffix scan costs $O(kn)=O(\pi n)$.
Distinct occurrences of $v$ begin at distance at least $\per(v)$.
Indeed, composing the witnesses of two occurrences at distance
$0<d<|v|$ gives $d\in\Per(v)$; hence $d\ge\per(v)$. A
nonoverlapping distance is at least $|v|\ge\per(v)$. Thus the number
$N_v$ of anchored checks and their total cost satisfy
\[
 N_v\le1+\frac{n}{\per(v)},\qquad
 O(N_v s)=O\!\left(\left(1+\frac{n}{\per(v)}\right)\per(v)\right)
          =O(n+m),
\]
where $s<\tfrac43\per(v)$. Preprocessing costs $O(m)$.

\noindent\emph{Text access.}
At each read of position $j$, let $b$ be the furthest text position read
up to and including that read. Since $a$ never decreases, $b\le a+|v|-1$.
The suffix scan reads at or after $a$, and anchored checks read
$T[a-s:a]$, so $j\ge a-s$. Hence $0\le b-j\le s+|v|-1=m-1$.
As in the algorithm of Galil and Seiferas~\cite{GalilS83}, a buffer
containing the last $m$ text symbols through position $b$ is sufficient.

\noindent\emph{Space.}
The decomposition and the scan are sequential, not nested. Each uses a
constant number of parameter-indexed arrays (first occurrences, window
counts, and a period witness) and $O(1)$ scalar words. Logical resets use
touched-index lists, so no operation allocates or clears an
alphabet-sized array afresh. Thus the total workspace is $O(1+|\Pi|)$;
together with \cref{thm:gs-decomposition,cor:hrp-fixed-witness},
the correctness and time bounds prove
the claim.
\end{proof}

\begin{example}[The factor $\pi$ is attained by \PerfectMatch]
\label{ex:pi-tight}
Let $P=\mathtt A_1\cdots\mathtt A_\pi\mathtt b$ with distinct
parameters $\mathtt A_i$ and a constant $\mathtt b$. Let $T$ consist
of at least two copies of the block
$\mathtt C_0\mathtt C_1\cdots\mathtt C_\pi$ of distinct parameters
(so $|\Pi|>\pi$ and $n\ge2m$). Since $|P|=\pi+1<k$, the pattern has no
$k$-HRP period, so $u$ is empty and $v=P$. At every start, $\pi$
distinct text parameters match $\mathtt A_1\cdots\mathtt A_\pi$ and
$\mathtt b$ then fails; as $l=\pi<k$, the restart shift is $1$. Thus the
scan makes exactly $(\pi+1)(n-m+1)=\Theta(\pi n)$ extension tests,
although $P$ never occurs: the bound of
\cref{thm:gs-matching} is tight for this algorithm.
\end{example}

Together, \cref{thm:gs-decomposition,thm:gs-matching} prove
\cref{thm:main}.

\section{Completion codes and periodicity}
\label{sec:bi-infinite-completions}
\label{app:completion-proofs}

\subsection{Witness-induced completions}

The first task is to compare $k$-HRP periods
before and after deleting a prefix. For ordinary strings, a periodic
shift preserves symbols literally, whereas for p-strings it may rename
parameters. We therefore turn a witnessed parameterized period of
$X=w[0:kp]$ into a bi-infinite sequence and encode it as an ordinary
word whose periodicity can be analyzed classically.

Two features determine the construction. First, consecutive length-$p$
blocks need not be literally equal. For $X=\mathtt{ABBA}$ and $p=2$,
literal copies of $X[0:2]=\mathtt{AB}$ form $\mathtt{ABAB}$, whereas the
second block of $X$ is $\mathtt{BA}$. A witness for $p$ swaps $\mathtt A$
and $\mathtt B$ and therefore produces the required second block. Second,
one application of the witness need not return a parameter to itself. For
$X=\mathtt{ABCA}$ and $p=1$, a witness can cycle
$\mathtt A\mapsto\mathtt B\mapsto\mathtt C\mapsto\mathtt A$, so
$\mathtt A$ returns only after $3=|\Pi_X|$ applications. Thus the
distance to the next equal parameter can be as large as
$p|\Pi_X|\le\pi p$; this accounts for the factor $\pi$ in the distance
bound proved below. Allowing both negative and positive powers of the
witness makes translations across deletion points convenient in the
period-propagation proof.

The representation of a finite periodic p-string by successive witness
images of its first block is known~\cite{ApostolicoG08,IdeguchiHYS23}.
The following definition extends it to all integer positions; we then
use its distance code to compare periods across prefix deletions.

\begin{definition}[Witness-induced bi-infinite completion]
\label{def:bi-infinite-completion}
Let $X\in(\Sigma\cup\Pi)^+$ and let $p\in\Per(X)$. Take the injective
renaming on $\Pi_{X[0:|X|-p]}$ induced by a witness for $p$ and complete
it to a permutation $f$ of $\Pi_X$. Let $B=X[0:p]$ be the base block.
The \emph{$(p,f)$-completion} of $X$ is the bi-infinite sequence
$W\colon\mathbb Z\to\Sigma\cup\Pi$ defined by
\[
 W[i+jp]=f^j(B[i])\qquad(0\le i<p,\ j\in\mathbb Z).
\]
Negative powers use the inverse permutation $f^{-1}$. When the witness
$f$ need not be specified, we call $W$ simply a \emph{$p$-completion}.
\end{definition}

Such a completion exists: the restricted witness is a partial injection
from $\Pi_X$ into $\Pi_X$, and its unused domain and image sets have the
same cardinality. Pairing those sets extends it to a permutation of
$\Pi_X$, which can in turn be extended by the identity on
$\Pi\setminus\Pi_X$.

\begin{lemma}[Basic properties of a completion]
\label{lem:completion-basic}
Let $W$ be the $(p,f)$-completion of $X\in(\Sigma\cup\Pi)^+$. Then $W$ is well-defined,
$W[0:|X|]=X$, and $W$ contains exactly the parameters occurring in $X$.
\end{lemma}
\begin{proof}
Every integer has a unique representation $i+tp$ with $0\le i<p$ and
$t\in\mathbb Z$. Because $f$ is a permutation, $f^t$ is defined for
every such $t$,
so the formula in \cref{def:bi-infinite-completion} defines $W$ uniquely.

For $0\le i<p$, we have $W[i]=B[i]=X[i]$. Now let $t\ge0$ satisfy
$i+tp<|X|$. Repeated application of the witness identity
$f(X[j])=X[j+p]$ for $0\le j<|X|-p$ gives
$W[i+tp]=f^t(B[i])=f^t(X[i])=X[i+tp]$.
Hence $W[0:|X|]=X$. Since $f$ permutes $\Pi_X$, the sequence $W$
introduces no other parameter; because it contains $X$, its occurring
parameters are exactly those of $X$.
\end{proof}

\subsection{Next-distance codes}

We encode a completion as a bi-infinite classical word.

\begin{definition}[Next-distance code]\label{def:next-distance-code}
Let $W\colon\mathbb Z\to\Sigma\cup\Pi$ be a bi-infinite sequence in which
every parameter occurrence has a later equal occurrence. The
\emph{next-distance code} $C_W$ of $W$ is the bi-infinite classical word
defined by
\[
 C_W[i]=
\begin{cases}
 W[i],&W[i]\in\Sigma,\\
 \min\{d>0:W[i+d]=W[i]\},&W[i]\in\Pi.
\end{cases}
\]
Constants and positive integer codes are treated as distinct symbols.
\end{definition}

\begin{lemma}[Basic properties of the code]\label{lem:code-basic}
Let $W$ be the $(p,f)$-completion of $X\in(\Sigma\cup\Pi)^+$. Then
$C_W$ is well-defined. If $|\Pi_X|\le\pi$, then every $i\in\mathbb Z$
with $W[i]\in\Pi$ satisfies $C_W[i]\le p|\Pi_X|\le\pi p$.
\end{lemma}
\begin{proof}
We have $W[r+p]=f(W[r])$ at every position $r$. If $W[r]\in\Pi$, its
orbit under the permutation $f$ returns to the same parameter within at
most $|\Pi_X|$ applications. Thus an equal parameter occurs within
distance $p|\Pi_X|$, proving both the existence of the minimum defining
$C_W[r]$ and the claimed bound.
\end{proof}

For a bi-infinite classical word $C$, we extend the period notation by
\[
 \Per(C)=\{p>0:C[i]=C[i+p]
                 \text{ for every }i\in\mathbb Z\}.
\]
We say that $C$ is \emph{periodic} if $\Per(C)\ne\emptyset$, and then put
$\per(C)=\min\Per(C)$.

\begin{example}[A bi-infinite completion and its code]\label{ex:next-code}
The first motivating word now illustrates both the completion and its
code. Let
$X=\mathtt{ABBA}$ and $p=2$. The swap
$f(\mathtt A)=\mathtt B$, $f(\mathtt B)=\mathtt A$ witnesses period
$2$. A window of the $(2,f)$-completion and its next-distance code is
\[
\setlength{\arraycolsep}{4pt}
\begin{array}{c|*{12}{w{c}{1.45em}}}
i       &-4&-3&-2&-1&0&1&2&3&4&5&6&7\\ \hline
W[i]    &\mathtt A&\mathtt B&\mathtt B&\mathtt A
        &\cellcolor{yellow!20}\mathtt A
        &\cellcolor{yellow!20}\mathtt B
        &\cellcolor{yellow!20}\mathtt B
        &\cellcolor{yellow!20}\mathtt A
        &\mathtt A&\mathtt B&\mathtt B&\mathtt A\\
C_W[i]  &3&1&3&1&3&1&3&1&3&1&3&1
\end{array}
\]
The shaded cells are $X=W[0:4]=\mathtt{ABBA}$, and $C_W[i]$ is the
distance to the next occurrence of the same parameter. Although
consecutive length-two blocks of $W$ alternate between $\mathtt{AB}$
and $\mathtt{BA}$, the code is the ordinary bi-infinite periodic word
$(3,1)^\mathbb Z$ of shortest period $2$.
\end{example}

Baker's finite previous-distance code~\cite{Baker96} writes $0$ at a
first occurrence, as in the original pBWT~\cite{GangulyST17}; some
indexing structures write $\infty$ instead~\cite{HashimotoHKYS22,KimC21}.
For $X=\mathtt{ABBA}$, neither $(0,0,1,3)$ nor $(\infty,\infty,1,3)$ has
classical period $2$, and the finite next-distance codes $(3,1,0,0)$
and $(3,1,\infty,\infty)$ fail likewise, whereas the bi-infinite code
above has period $2$. The previous-distance direction would also work on $W$; we
use next distances because, for a substring of period $q$, only its last
$\pi q$ codes can depend on the continuation.

\begin{example}[Finite and completion codes]
\label{ex:completion-finite-codes}
Consider
$X=\mathtt{AaBAC\,BaCBA\,CaACB}$. The shift $5$ has a witness $f$ given by
$\mathtt A\mapsto\mathtt B\mapsto\mathtt C\mapsto\mathtt A$, with
$f(\mathtt a)=\mathtt a$: applying this same renaming maps the first
length-five block to the second, and the second to the third.
No $1\le q<5$ is a period, since $X[1]=\mathtt a$ but
$X[1+q]\ne\mathtt a$. Thus $\per(X)=5$.
Now put $B=X[0:5]=\mathtt{AaBAC}$. Then $X=Bf(B)f^2(B)$, and its
$(5,f)$-completion $W$ continues these blocks in both directions.

For comparison, let $\mathit{prev}_X[i]$ be the distance to the
previous equal parameter in $X$, or $0$ at its first occurrence;
define $\mathit{next}_X[i]$ using the next equal parameter, or $0$
at its last occurrence. Both codes leave constants unchanged and are
undefined outside $0\le i<15$. The following table compares them with
$W$ and $C_W$. Blue cells mark $X$; the highlighted zeros mark the
first and last occurrences of its parameters.
\begingroup
\small
\setlength{\arraycolsep}{1.4pt}
\renewcommand{\arraystretch}{1.12}
\[
\begin{array}{r|*{5}{w{c}{1.20em}}|*{5}{w{c}{1.20em}}|*{5}{w{c}{1.20em}}|*{5}{w{c}{1.20em}}|*{5}{w{c}{1.20em}}}
i &-5&-4&-3&-2&-1&0&1&2&3&4&5&6&7&8&9&10&11&12&13&14&15&16&17&18&19\\ \hline
X[i]
 & & & & &
 &\cellcolor{blue!8}\mathtt A&\cellcolor{blue!8}\mathtt a&\cellcolor{blue!8}\mathtt B&\cellcolor{blue!8}\mathtt A&\cellcolor{blue!8}\mathtt C
 &\cellcolor{blue!8}\mathtt B&\cellcolor{blue!8}\mathtt a&\cellcolor{blue!8}\mathtt C&\cellcolor{blue!8}\mathtt B&\cellcolor{blue!8}\mathtt A
 &\cellcolor{blue!8}\mathtt C&\cellcolor{blue!8}\mathtt a&\cellcolor{blue!8}\mathtt A&\cellcolor{blue!8}\mathtt C&\cellcolor{blue!8}\mathtt B
 & & & & &\\
\mathit{prev}_X[i]
 & & & & &
 &\cellcolor{orange!15}0&\mathtt a&\cellcolor{orange!15}0&3&\cellcolor{orange!15}0
 &3&\mathtt a&3&3&6
 &3&\mathtt a&3&3&6
 & & & & &\\
\mathit{next}_X[i]
 & & & & &
 &3&\mathtt a&3&6&3
 &3&\mathtt a&3&6&3
 &3&\mathtt a&\cellcolor{orange!15}0&\cellcolor{orange!15}0&\cellcolor{orange!15}0
 & & & & &\\ \hline
 &\multicolumn{5}{c|}{f^{-1}(B)}
 &\multicolumn{5}{c|}{B}
 &\multicolumn{5}{c|}{f(B)}
 &\multicolumn{5}{c|}{f^2(B)}
 &\multicolumn{5}{c}{f^3(B)=B}\\
W[i]
 &\mathtt C&\mathtt a&\mathtt A&\mathtt C&\mathtt B
 &\mathtt A&\mathtt a&\mathtt B&\mathtt A&\mathtt C
 &\mathtt B&\mathtt a&\mathtt C&\mathtt B&\mathtt A
 &\mathtt C&\mathtt a&\mathtt A&\mathtt C&\mathtt B
 &\mathtt A&\mathtt a&\mathtt B&\mathtt A&\mathtt C\\
C_W[i]
 &3&\mathtt a&3&6&3
 &3&\mathtt a&3&6&3
 &3&\mathtt a&3&6&3
 &3&\mathtt a&3&6&3
 &3&\mathtt a&3&6&3
\end{array}
\]
\endgroup
Neither finite code has classical period $5$: for example,
$\mathit{prev}_X[0]=0\ne3=\mathit{prev}_X[5]$, and
$\mathit{next}_X[7]=3\ne0=\mathit{next}_X[12]$.
The completion supplies the occurrences beyond the boundaries of $X$,
giving $C_W=(3,\mathtt a,3,6,3)^{\mathbb Z}$ with classical minimum
period $5$. In particular, $W[13]=\mathtt C$ next occurs at position
$19$, so $C_W[13]=6$, although $\mathit{next}_X[13]=0$.
This also shows that a next distance can exceed the period.
\end{example}

\subsection{Minimum-period preservation and code agreement}

We next prove the three coding lemmas that yield a lower bound on
periods of substrings of a completion.

\begin{lemma}[Classical periodic encoding]\label{lem:gs-code}
Let $W$ be the $(p,f)$-completion of $X\in(\Sigma\cup\Pi)^+$, where
$p=\per(X)$. Then $\per(C_W)=p$.
\end{lemma}
\begin{proof}
Shifting $W$ by $p$ applies $f$. This preserves every constant and every
equality relation between parameters, so $C_W[i+p]=C_W[i]$ for every
$i\in\mathbb Z$, and hence $p\in\Per(C_W)$.

Let $r\in\Per(C_W)$. If $r\ge|X|$, then $r\ge p$. Suppose now that
$r<|X|$.
Join each parameter position of $W$ to the next position carrying the
same parameter. If a parameter lies on a cycle of length $h$ in $f$,
then $W[i+hp]=W[i]$ at each of its positions $i$. Thus every occurring
parameter appears arbitrarily far in both directions, and its
consecutive occurrences form one connected component, with no finite
endpoint. The connected components of this graph are therefore exactly
the occurrence sets of the individual parameters. Because
constants and integer codes are distinct types, translation by $r$ maps
parameter positions to parameter positions. If $(i,i+e)$ is an edge,
then $C_W[i]=e=C_W[i+r]$, so $(i+r,i+r+e)$ is also an edge.
Translation by $r$ and by $-r$ therefore preserves all edges and
permutes the connected components. It induces a bijection $g$ on
$\Pi_X$; extend $g$ by the identity on $\Pi\setminus\Pi_X$.
At every constant position, equality of the code
symbols gives $W[i+r]=W[i]$. Extending $g$ by the identity on constants
therefore gives $W[i+r]=g(W[i])$ for all $i$. By
\cref{lem:completion-basic}, $W[0:|X|]=X$, and therefore
$g(X[0:|X|-r])=X[r:|X|]$. Thus $r\in\Per(X)$ and
$p=\per(X)\le r$. Every period of $C_W$ is therefore at least $p$.
Since $p\in\Per(C_W)$, we conclude that $\per(C_W)=p$.
\end{proof}

The second fact compares $C_W$ with the $q$-periodic code of a
$q$-completion of a substring $Y$. The codes agree except possibly in
the final $\pi q$ positions, whose next equal occurrences may lie beyond
$Y$; discarding them transfers period $q$ to the aligned part of $C_W$.

\begin{lemma}[Code agreement after discarding the right-boundary margin]
\label{lem:code-agreement}
Let $W$ be a bi-infinite sequence with next-distance code $C_W$, and let
$Y$ be a substring of $W$ starting at position $\ell\in\mathbb Z$. Suppose that
$|\Pi_Y|\le\pi$, $q\in\Per(Y)$, and $|Y|\ge(\pi+1)q$, and put
$M=|Y|-\pi q$. For every $q$-completion $\widehat W$ of $Y$,
\[
 C_W[\ell:\ell+M]=C_{\widehat W}[0:M]
 \quad\text{and}\quad
 q\in\Per(C_W[\ell:\ell+M]).
\]
\end{lemma}
\begin{proof}
Fix $0\le i<M$. If $Y[i]\in\Sigma$, then
$C_W[\ell+i]=Y[i]=C_{\widehat W}[i]$. Suppose that $Y[i]\in\Pi$. By
\cref{lem:code-basic}, the next
occurrence of $Y[i]$ in $\widehat W$ is at distance at most
$q|\Pi_Y|\le\pi q$. Since $i<M=|Y|-\pi q$, this occurrence lies in
$\widehat W[0:|Y|]=Y$. The two sequences $W[\ell:\ell+|Y|]$ and
$\widehat W[0:|Y|]$ are both equal to $Y$, so the nearest next occurrence
of $Y[i]$ is at the same offset in both. Hence
$C_W[\ell+i]=C_{\widehat W}[i]$. This holds for every $0\le i<M$, and
therefore $C_W[\ell:\ell+M]=C_{\widehat W}[0:M]$. Finally, shifting
$\widehat W$ by $q$ applies its witness, so
$q\in\Per(C_{\widehat W})$. The bound $|Y|\ge(\pi+1)q$ gives $M\ge q$,
so
$q\in\Per(C_{\widehat W}[0:M])$, and the code equality gives
$q\in\Per(C_W[\ell:\ell+M])$.
\end{proof}
The remaining fact is an elementary property of ordinary periodic
words: a period of a sufficiently long finite window is a period of the
whole bi-infinite word.

\begin{lemma}[Bi-infinite period propagation]
\label{lem:bi-infinite-propagation}
Let $C$ be a periodic bi-infinite classical word. For $\ell\in\mathbb Z$,
$q>0$, and $M\ge\per(C)+q$, if $q\in\Per(C[\ell:\ell+M])$, then
$q\in\Per(C)$.
\end{lemma}
\begin{proof}
Put $p=\per(C)$. Since $M-q\ge p$, the interval $[\ell,\ell+M-q)$ contains a
representative of every residue class modulo $p$. For any $j\in\mathbb Z$,
choose $i$ in this interval with $i\equiv j\pmod p$. Then
$C[j]=C[i]=C[i+q]=C[j+q]$. The first and last equalities use
$p\in\Per(C)$, and the middle equality uses
$q\in\Per(C[\ell:\ell+M])$. Hence $q\in\Per(C)$.
\end{proof}
The coding lemmas now give the required lower bound.

\begin{lemma}[Period lower bound in a completion]
\label{lem:completion-period-lower-bound}
Let $X\in(\Sigma\cup\Pi)^+$ satisfy $|\Pi_X|\le\pi$, put
$p=\per(X)$, and let $W$ be a $p$-completion of $X$. For
$\ell\in\mathbb Z$, $L>0$, and $q\in\Per(W[\ell:\ell+L])$, if
$L-\pi q\ge p+q$, then $p\le q$.
\end{lemma}
\begin{proof}
Put $M=L-\pi q$. Since $|\Pi_{W[\ell:\ell+L]}|\le|\Pi_X|\le\pi$ and
$L=M+\pi q\ge(\pi+1)q$, \cref{lem:code-agreement} gives the first
implication below. By \cref{lem:gs-code}, $\per(C_W)=p$; because
$M\ge p+q$, \cref{lem:bi-infinite-propagation} gives the second
implication:
\[
q\in\Per(W[\ell:\ell+L])
\Longrightarrow q\in\Per(C_W[\ell:\ell+M])
\Longrightarrow q\in\Per(C_W)
\Longrightarrow p\le q.
\]
The last implication follows from the definition of the minimum period.
\end{proof}

\subsection{Completion stability and HRP separation}

\begin{theorem}[Completion stability]\label{thm:completion-stability}
Let $X\in(\Sigma\cup\Pi)^+$ satisfy $|\Pi_X|\le\pi$, put
$p=\per(X)$, and let $W$ be a $p$-completion of $X$. Every substring
$Y$ of $W$ with $|Y|\ge(\pi+2)p$ satisfies $\per(Y)=p$.
\end{theorem}
\begin{proof}
Put $q=\per(Y)$ and write $Y=W[\ell:\ell+|Y|]$. Shifting $W$ by $p$ applies
the witness permutation, so $p\in\Per(Y)$ and hence $q\le p$. Moreover,
\[
 |Y|-\pi q
 \ge(\pi+2)p-\pi q
 =p+q+(\pi+1)(p-q)
 \ge p+q.
\]
Thus \cref{lem:completion-period-lower-bound} gives $p\le q$, and hence
$q=p$.
\end{proof}

\begin{example}[Completion stability through the three coding lemmas]
\label{ex:completion-stability}
Continue \cref{ex:completion-finite-codes}, taking the tight bound
$\pi=|\Pi_X|=3$.  First, \cref{lem:gs-code} turns the parameterized
period of $W$ into the ordinary minimum period
$\per(C_W)=5$.  This is visible directly: the constant $\mathtt a$
occurs in $C_W$ exactly at positions congruent to $1$ modulo $5$, so
no positive integer smaller than $5$ can be a period of $C_W$.

The original word $X$ has length $15<20=(\pi+1)5$, so it illustrates
the boundary problem but is too short for \cref{lem:code-agreement}
with $q=5$.  Fix any $\ell\in\mathbb Z$ and put
\[
 Y_\ell=W[\ell:\ell+25].
\]
Shifting $W$ by $5$ applies $f$, so every $Y_\ell$ has period $5$.  For a
concrete view of the code agreement, take $\ell=0$; then
$Y_0=\mathtt{AaBAC\,BaCBA\,CaACB\,AaBAC\,BaCBA}$.  For $q=5$, the
lemma discards the final $\pi q=15$ positions and puts $M=25-15=10$.
For every $5$-completion $\widehat W$ of $Y_0$, it gives
\[
 C_W[0:10]=C_{\widehat W}[0:10]
   =(3,\mathtt a,3,6,3)^2,
 \qquad 5\in\Per(C_W[0:10]).
\]
The discarded suffix is a uniform safety margin: before it, the next
equal occurrence needed by a code symbol is forced to lie inside $Y_0$,
so the code cannot depend on how $Y_0$ is continued.

The more important use is independent of the choice $\ell=0$.  Return to
an arbitrary $\ell\in\mathbb Z$ and put $q=\per(Y_\ell)$.  Since $Y_\ell$ has
period $5$, we have $q\le5$.  The following two lemmas require different
length bounds.  First,
$25\ge4q=(\pi+1)q$, so \cref{lem:code-agreement} applies with
$M=25-3q$ and shows that the code substring $C_W[\ell:\ell+M]$ has period $q$.
Moreover,
$M-(5+q)=20-4q\ge0$.  Since $\per(C_W)=5$, this is precisely
$M\ge\per(C_W)+q$, the hypothesis of
\cref{lem:bi-infinite-propagation}; hence $q\in\Per(C_W)$.  Together,
the three coding lemmas give the chain
\[
 q\in\Per(Y_\ell)
 \Longrightarrow q\in\Per(C_W[\ell:\ell+M])
 \Longrightarrow q\in\Per(C_W)
 \Longrightarrow 5\le q.
\]
Together with $q\le5$, this gives $\per(Y_\ell)=5$ for every $\ell\in\mathbb Z$.
The same calculation only gains slack when $25$ is replaced by any
larger length.  Hence every substring of $W$ of length at least
$25=(\pi+2)5$ has minimum period $5$, which is
\cref{thm:completion-stability} for this example.
\end{example}

The following is the fixed-prefix characterization
of~\cite{IdeguchiHYS23} for our threshold $k=\pi+5$. We prove it here
using completion stability.

\begin{corollary}[Prefix characterization of $k$-HRP periods]
\label{cor:hrp-fixed-witness}
Let $k=\pi+5$, and let $w\in(\Sigma\cup\Pi)^+$ satisfy
$|\Pi_w|\le\pi$. For every positive integer $p$,
\[
 p\in\mathcal H_k(w)
 \quad\Longleftrightarrow\quad
 \per(w[0:L])=p
 \text{ for some }kp\le L\le|w|.
\]
\end{corollary}
\begin{proof}
The forward implication follows from \cref{def:hrp} by taking $L=kp$.
Conversely, suppose such an $L$ exists. Put $X=w[0:L]$ and let $W$
be a $p$-completion of $X$. Since $W[0:L]=X$ by
\cref{lem:completion-basic} and $kp\le L$, the substring
$Y=W[0:kp]$ equals $w[0:kp]$. Its length satisfies
$kp\ge(\pi+2)p$, so \cref{thm:completion-stability} gives
$\per(w[0:kp])=p$. By \cref{def:hrp}, this means
$p\in\mathcal H_k(w)$.
\end{proof}

\begin{theorem}[Separation of $k$-HRP periods]\label{thm:hrp-separation}
Let $k=\pi+5$. For $w\in(\Sigma\cup\Pi)^+$ with $|\Pi_w|\le\pi$, if
$p_1,p_2\in\mathcal H_k(w)$ and $p_1<p_2$, then $4p_1<p_2$.
\end{theorem}
\begin{proof}
Let $X_i=w[0:kp_i]$, so $\per(X_i)=p_i$, and let $W$ be a
$p_2$-completion of $X_2$. Then $W[0:kp_1]=X_1$, and hence
$p_1\in\Per(W[0:kp_1])$. Since $p_1<p_2$, the contrapositive of
\cref{lem:completion-period-lower-bound}, with
$(p,q,L)=(p_2,p_1,kp_1)$, gives
$kp_1-\pi p_1<p_2+p_1$. Therefore
$p_2>(k-\pi-1)p_1=4p_1$.
\end{proof}

\subsection{Limits of fixed thresholds}\label{app:fixed-threshold}

\begin{remark}[Why no fixed threshold gives factor-four separation]
\label{rem:fixed-hrp-threshold}
Replace $k$ in \cref{def:hrp} by a fixed integer $h\ge1$ independent
of $\pi$. No such threshold guarantees factor-four separation. For
$h=4$, the all-parameter word $\mathtt{ABCDAECF}$ has $h$-HRP periods
$1$ and $2$, since its length-$4$ and length-$8$ prefixes have minimum
periods $1$ and $2$. The construction below gives examples for every $h$.
In these examples $p_2/p_1=2$, which rules out every strict
separation $c p_1<p_2$ with $c\ge2$, but does not rule out $c<2$. Our threshold
$k=\pi+5$ depends on $\pi$, so \cref{thm:hrp-separation} is unaffected.
\end{remark}

\begin{proof}[Construction for arbitrary $h$]
For $h=1$, a parameter followed by a constant has $1$-HRP periods $1$
and $2$. For $h\ge2$, put $r=\lceil h/2\rceil$ and take distinct
parameters $\mathtt A_0,\ldots,\mathtt A_{r-1},
\mathtt B_0,\ldots,\mathtt B_{h-1}$. Define the word $w$ of length $2h$ by
\[
 w[2t]=\mathtt A_{t\bmod r}
 \quad\text{and}\quad
 w[2t+1]=\mathtt B_t
 \qquad(0\le t<h).
\]
Its first $h$ symbols are distinct, so $\per(w[0:h])=1$.
The whole word has period $2$, witnessed by the permutation
$f(\mathtt A_i)=\mathtt A_{(i+1)\bmod r}$ and
$f(\mathtt B_j)=\mathtt B_{(j+1)\bmod h}$. Since $r<h$, both occurrences
of $\mathtt A_0$ at positions $0$ and $2r$ have successors in $w$.
A witness for period $1$ would have to send $\mathtt A_0$ to both
$w[1]=\mathtt B_0$ and $w[2r+1]=\mathtt B_r$. These are distinct,
so $\per(w)=2$. Therefore $1$ and $2$ are both $h$-HRP periods.
The word uses $h+\lceil h/2\rceil$ parameters. At $h=4$ this construction
gives $\mathtt{ABCDAECF}$ after renaming the parameters.
\end{proof}

\section{Constructing the perfect decomposition}\label{sec:existence}
\label{app:proofs}

We prove \cref{thm:gs-decomposition} using the completion-code results
of \cref{sec:bi-infinite-completions}. The construction extends the
Galil--Seiferas method~\cite{GalilS83} in the $k$-HRP and $k$-perfect
formulation of Crochemore and Rytter~\cite{CrochemoreR95}; its
prefix-period search builds on~\cite{IdeguchiHYS23}.

\subsection{The decomposition algorithm and its correctness}
\label{sec:delete-shorter-hrp}
\label{sec:gs-delete}

\PerfectDecompose{}, whose full pseudocode is \cref{alg:gs-decompose}
below, starts with $s=0$. At each iteration it finds the
two smallest $k$-HRP periods $p_1<p_2$ of $w=P[s:]$ and the reach $R$
of $p_1$ by calling \routinename{FirstTwoHRP}
(\cref{alg:gs-two} in \cref{sec:gs-impl}); missing values are
$\bot$. If there is no second period, the algorithm
returns $(s,k,p_1,R)$, since $w$ is already $k$-simple. Otherwise, it
performs the deletion phase below and advances $s$ by the deleted
length.

For a bi-infinite sequence $W$, write $W[t:]$ for its right-infinite
tail beginning at $t$. A positive integer $q$ is a \emph{$k$-HRP period}
of this tail if $\per(W[t:t+kq])=q$; only this finite prefix is tested.

In a \emph{deletion phase}, put $p=p_2$, $X=w[0:kp]$, and choose a
$p$-completion $W$ of $X$. Starting at $t=0$, repeatedly take the
smallest $k$-HRP period $q<p$ of $W[t:]$ and set $t\gets t+q$, until
no such period remains. Then set $s\gets s+t$ and repeat the outer
iteration. The completion is accessed virtually, without storing it
(\cref{sec:gs-virtual}).

\begin{algorithm}[tbp]
\caption{\PerfectDecompose$(P)$: a parameterized $k$-perfect decomposition}\label{alg:gs-decompose}
\begin{algorithmic}[1]
\Require A read-only pattern $P\in(\Sigma\cup\Pi)^+$.
\Ensure Return $(s,k,p_1,R)$ describing the decomposition of \cref{thm:gs-decomposition}: $P=P[0:s]P[s:]$, with possible suffix $k$-HRP period and reach $(p_1,R)$, or $(\bot,\bot)$.
\State $\pis\gets\max(1,|\Pa_\patternString|)$; $k\gets\pis+5$; $s\gets0$
\Loop
 \State $w\gets\operatorname{view}(\patternString[s:])$ \Comment{reference and range bounds only; no copying}
 \State $(p_1,R,p_2)\gets\Call{FirstTwoHRP}{w,\pi}$
 \If{$p_2=\bot$} \State \Return $(s,k,p_1,R)$ \EndIf
 \State construct a period-$p_2$ witness $f$ and completion $W$ of $w[0:kp_2]$ (\cref{sec:gs-virtual})
 \State $t\gets0$
 \Loop
  \State $q\gets$ smallest $k$-HRP period below $p_2$ of $W[t:]$ \Comment{bounded search in \cref{sec:gs-virtual}}
  \If{$q=\bot$} \State \textbf{break} \EndIf
  \State $t\gets t+q$
 \EndLoop
 \State $s\gets s+t$
\EndLoop
\end{algorithmic}
\end{algorithm}

\begin{samepage}
\begin{lemma}[One-period deletion]\label{lem:gs-delete}
For $|\Pi_w|\le\pi$ and any $p\in\mathcal H_k(w)$,
the deletion phase described above has the following properties,
for any choice of its period witness:
\begin{enumerate}[(i)]
\item the deleted periods never decrease;
\item the process terminates, and the total deleted length satisfies
      $0\le t<p$;
\item for the actual word $w'=w[t:]$,
      $\mathcal H_k(w')\cap[1,p)=\emptyset$ and $\per(w')\ge p$.
\end{enumerate}
These conclusions do not depend on the continuation of $w$ after $X$.
\end{lemma}
\end{samepage}

\Cref{lem:gs-delete} is the parameterized counterpart of Lemma~3 and the
following remark in Galil and Seiferas~\cite{GalilS83}. Their proof uses
the literal infinite repetition of a primitive word. Our completion
repeats only up to a parameter permutation, so we use the next-distance
code to recover the equalities needed for the deletion bound.

\begin{proof}[Proof of \cref{lem:gs-delete}]
Write $C=C_W$. Since $p\in\mathcal H_k(w)$ and $X=w[0:kp]$,
we have $\per(X)=p$, so \cref{lem:gs-code} gives $\per(C)=p$.
Suppose the process deletes $q$ at position
$\ell$, and let $Y=W[\ell:\ell+kq]$, so $\per(Y)=q$. Let $\widehat W$ be a
$q$-completion of $Y$ and write $\widehat C=C_{\widehat W}$. By
\cref{lem:gs-code,lem:code-agreement},
$C[\ell:\ell+5q]=\widehat C[0:5q]$ and $\per(\widehat C)=q$.
For every $\lambda\in\{3,4,5\}$, we have
$q\in\Per(C[\ell:\ell+\lambda q])$. If the substring had a period $r<q$, then
$\lambda q\ge q+r$, and
\cref{lem:bi-infinite-propagation} would give $r\in\Per(\widehat C)$.
Consequently, $\per(C[\ell:\ell+\lambda q])=q$ for every
$\lambda\in\{3,4,5\}$.

\emph{Deletion periods do not decrease.}
Let $r$ be the deletion period following $q$. Immediately before deleting
$q$, recall that $Y=W[\ell:\ell+kq]$.
If $kr\le(k-1)q$, the period-$q$ witness gives
$W[\ell:\ell+kr]\equiv W[\ell+q:\ell+q+kr]$. The latter substring is
the length-$kr$ prefix after deleting $q$ and has minimum period $r$.
Since minimum period is invariant under p-matching, the former prefix
also has minimum period $r$. Thus $r$ was a $k$-HRP period before the
deletion, and the choice of $q$ gives $q\le r$.
If $kr>(k-1)q$, consider two subcases. If $r>(k-1)q$, then already
$q<r$. If $r\le(k-1)q$, the substring
$W[\ell+q:\ell+kq]$ is a prefix of the next length-$kr$ window and
therefore inherits period $r$. It is also a substring of $Y$ of length
at least $(\pis+2)q$. By \cref{thm:completion-stability}, applied to a
$q$-completion of $Y$ (note $\per(Y)=q$), its minimum period is $q$.
Since $r$ is one of its periods, $q\le r$. Thus the deletion periods do
not decrease.

\emph{The process terminates.}
If it did not terminate, its nondecreasing integer deletion periods,
all smaller than $p$, would eventually stabilize at some $q<p$.
The length-$4q$ code substrings at consecutive deletion positions all
have period $q$. Once the deletion period stabilizes, these substrings
cover a right-infinite tail $C[e:]$, so that tail has period $q$. For
any $i\in\mathbb Z$, choose $j\ge e$ with $j\equiv i\pmod p$. Then
$C[i]=C[j]=C[j+q]=C[i+q]$.
Thus $q\in\Per(C)$, contradicting $\per(C)=p$.

\emph{The total deleted length is smaller than $p$.}
Suppose instead that $S\ge p$ is the first deletion endpoint to reach
or pass $p$. The deletion intervals ending at or before $S$ partition
$[0,S)$, so $S-p$ is either an earlier deletion start or lies strictly
inside a unique earlier deletion interval.
If $S-p$ is an earlier deletion start, the period-$p$ witness makes the
tails at $S-p$ and $S$ globally p-match. Because the deletion rule is
deterministic and always chooses the smallest eligible period, the same
sequence of deletions would then repeat forever, contradicting
termination.
Otherwise $S-p$ lies strictly inside the unique earlier deletion interval
$[\ell,\ell+q_0)$; put $\delta=S-p-\ell$, so $0<\delta<q_0$.
The equality above for $\lambda=3$ gives
$\per(C[\ell:\ell+3q_0])=q_0$. We claim, by induction over subsequent
deletions, that the same length-$3q_0$ code word begins at every later
deletion start or endpoint. The first step from $\ell$ deletes $q_0$ and
preserves this word at its endpoint. For the induction step, let
$q'\ge q_0$ be the next deleted period. Its first $4q'$ codes are
$q'$-periodic and
$3q_0\le3q'$, so the deletion preserves the first $3q_0$ codes.
Thus $C[\ell:\ell+3q_0]=C[S:S+3q_0]=C[S-p:S-p+3q_0]$.
The last equality uses the classical period $p$ of $C$.
The overlap gives
$\delta\in\Per(C[\ell:\ell+3q_0])$, contradicting $0<\delta<q_0$.

\emph{The actual continuation is irrelevant.}
We have proved that every deletion start satisfies $t<p$. For such a
$t$, we have $|X[t:]|>(k-1)p$ and
$\per(X[t:])=p$ by \cref{thm:completion-stability}.
Consider $q<p$.
If $kq\le kp-t$, the entire witnessing prefix lies inside $X$. Since
$W[0:|X|]=X$ by \cref{lem:completion-basic}, $q$ is a $k$-HRP period of
$W[t:]$ if and only if it is a $k$-HRP period of the actual suffix $w[t:]$.
If $kq>kp-t$, a period-$q$ witness would give period $q$ to
the entire substring $X[t:]$, which is impossible.
Thus $W[t:]$ and $w[t:]$ have exactly the same $k$-HRP periods below
$p$. At termination, the former has no such period, so neither does
the latter. Moreover, $X[t:]$ is a prefix
of $w[t:]$ and has minimum period $p$, so any period smaller than $p$ of
$w[t:]$ would restrict to the same period of $X[t:]$. Therefore
$\per(w[t:])\ge p$.

\end{proof}

The inner loop therefore terminates safely. We now use its guarantees
and the separation of HRP periods to prove the structural claims of
\cref{thm:gs-decomposition} for \PerfectDecompose{}.

\begin{proof}[Proof of \cref{thm:gs-decomposition}: structural claims]
Initially $s=0$. In a phase with two smallest HRP periods $p_1<p_2$,
\cref{lem:gs-delete} gives $0<t<p_2$: the first deletion is positive
because $p_1$ is eligible. Afterwards, every HRP period and the minimum
period of the new suffix are at least $p_2$.
Maintain $s<\tfrac43\per(P[s:])$ and, when a first HRP period $p_1$
exists, $s<\tfrac43p_1$. These hold initially and are preserved because
\cref{thm:hrp-separation} gives
$s+t<\tfrac43p_1+p_2<\tfrac43p_2$.
Each phase increases $s$ while leaving a nonempty suffix, so the process
terminates. Its stopping condition makes $v=P[s:]$ $k$-simple, and the
invariants give the two bounds on $|u|=s$.

No parameter disappears: $X=w[0:kp_2]$ has minimum period $p_2$, and
$|X[t:]|=kp_2-t>(k-1)p_2\ge\pi p_2$. By \cref{lem:L31}, $X[t:]$
contains every parameter of $X$. Every parameter occurring in the
deleted prefix $w[0:t]$ belongs to $X$ and therefore also occurs in
$X[t:]$. Every parameter of $w$ not occurring in $w[0:t]$ already has
an occurrence in $w[t:]$. Hence $\Pi_{w[t:]}=\Pi_w$ in every phase, and
therefore $\Pi_v=\Pi_P$.
\end{proof}

\subsection{Finding the first two HRP periods}
\label{sec:linear-construction}
\label{sec:gs-impl}

We adapt the prefix-period search of~\cite{IdeguchiHYS23} to find the
first two $k$-HRP periods, following the search strategy
of~\cite{GalilS83}. The procedure \routinename{FirstTwoHRP} keeps the
candidate cutoff of~\cite{IdeguchiHYS23} and computes first positions
only when needed. The bounds below let us sum its costs over all
deletion phases.

Throughout this subsection, $w$ is nonempty, $\pi$ is a fixed bound
with $\pi\ge\max(1,|\Pi_w|)$, and $k=\pi+5$.

\begin{lemma}[Finding the first two $k$-HRP periods]\label{lem:gs-two}
For a word $w$ of length $N$, the procedure
\routinename{FirstTwoHRP}$(w,\pi)$ finds
the smallest two $k$-HRP periods in $O(kp_2)$ time if a second period
$p_2$ exists, without reading at or beyond $kp_2$. If fewer than two
exist, the procedure stops either upon reaching the end of $w$ or as
soon as the candidate exceeds $N/k$. It makes at most
$3N+\lfloor N/k\rfloor$ extension tests in $O(N)$ total time, gives the
reach of the first period, and uses $O(1+|\Pi|)$ extra words.
\end{lemma}

\begin{algorithm}[tbp]
\caption{\routinename{FirstTwoHRP}$(w,\pi)$: the first two $k$-HRP periods}\label{alg:gs-two}
\begin{algorithmic}[1]
\Require A read-only view $w\in(\Sigma\cup\Pi)^+$ and a fixed bound $\pi\ge\max(1,|\Pi_w|)$; $k=\pi+5$.
\Ensure Return $(p_1,R,p_2)$: the first $k$-HRP period $p_1$ and its reach $R=R_w(p_1)$, and the second $k$-HRP period $p_2$; missing values are $\bot$.
\State $c\gets1$; $l\gets0$; $H\gets0$; $p_1\gets\bot$; $R\gets\bot$
\State initialize $F$ as logically unset and $\mathit{cnt}$ as logically zero
\While{$c+l<|w|$ and $kc\le|w|$}
 \If{$w[l]\in\Pi$ and $F[w[l]]=\bot$}
  \State $F[w[l]]\gets l$
 \EndIf
 \If{\textsc{Extend} succeeds on $w[0:l]$ and $w[c:c+l]$}
  \State insert $w[c+l]$ into $\mathit{cnt}$; $l\gets l+1$
  \If{$c+l\ge kc$ and $c+l>H$ and $p_1\ne c$}
   \If{$p_1\ne\bot$} \State \Return $(p_1,R,c)$ \Comment{second period $p_2=c$} \EndIf
   \State $p_1\gets c$
  \EndIf
 \Else
  \State $H\gets\max(H,c+l)$
  \If{$p_1=c$} \State $R\gets c+l$ \EndIf
  \If{$p_1\ne\bot$ and $kp_1\le l\le R$}
   \State remove $w[c:c+p_1]$ from $\mathit{cnt}$; $(c,l)\gets(c+p_1,l-p_1)$
  \Else
   \State remove $w[c:c+l]$ from $\mathit{cnt}$; $(c,l)\gets(c+\lfloor l/k\rfloor+1,0)$
  \EndIf
 \EndIf
\EndWhile
\If{$p_1\ne\bot$ and $R=\bot$} \State $R\gets|w|$ \EndIf
\State \Return $(p_1,R,\bot)$ \Comment{zero or one $k$-HRP period}
\end{algorithmic}
\end{algorithm}

All substrings and virtual strings are views represented by endpoints
and a constant number of integers.

We write \textsc{Extend} for the constant-time test of \cref{lem:extend},
applied to the current views, without updating $\mathit{cnt}$.

\begin{proof}[Proof of \cref{lem:gs-two}]
\routinename{FirstTwoHRP} adapts the prefix-period list method
of~\cite{IdeguchiHYS23} to the search for the first two periods used
in~\cite{GalilS83}. It returns when the second $k$-HRP period is found
and builds first positions lazily. Its candidate shift is $c$ and its
matched length is $l$, so
$w[0:l]\pmatch w[c:c+l]$. At the start of a candidate, $H$ is the
maximum mismatch frontier among the candidates already inspected,
or $0$ if there have been none.

\emph{Joint induction for detection and safe shifts.}
We prove these two properties together, by induction over successful
extensions and candidate shifts. Besides the current self-match, maintain
that every $r<c$ satisfies $R_w(r)\le H$ and every $k$-HRP period below
$c$ has already been detected. Before the procedure returns a second
period, at most one such period has been recorded. These invariants hold
initially at $c=1$, $l=H=0$.

\emph{Detection at the current candidate.}
A successful extension preserves the self-match and the invariants for
smaller candidates. If its frontier $c+l$ exceeds $H$, no smaller
candidate is a period of $w[0:c+l]$, so
$c=\per(w[0:c+l])$. Thus the recording test can only record a $k$-HRP
period, by \cref{cor:hrp-fixed-witness}.
Conversely, suppose the current candidate $c$ is a $k$-HRP period.
Every smaller candidate has reach below $kc$, since otherwise it would
give $w[0:kc]$ a period smaller than $c$. In particular, $H<kc$.
When the scan enters $c$, its frontier is either $c$ (initially or
after a restart) or the unchanged mismatch frontier of the previous
candidate (after an overlap shift). The latter is at most $H$, because
the mismatch updates $H$ before the shift. Thus the initial frontier
at $c$ is below $kc$. Since $c$ is a period of $w[0:kc]$, extensions
succeed until the frontier reaches $kc$. The recording test detects
$c$ at this step.

\emph{Safety of the next shift.}
At a mismatch, first update $H$ with $c+l=R_w(c)$, and set $R=c+l$
if $p_1=c$, as in the pseudocode. If $l=0$, the unit shift is safe.
For $l>0$, put $r_0=\per(w[0:l])$. If $r_0\le l/k$, then
\cref{cor:hrp-fixed-witness} makes $r_0$ a $k$-HRP period. Also
$r_0\le c$: if $l\ge c$, the current self-match gives period $c$,
and otherwise $r_0\le l<c$.
If $r_0<c$, the induction hypothesis says that it was already detected.
If $r_0=c$, then $l\ge kc$, so the detection argument above says that
$c$ was recorded before this mismatch. In either case, unless a second
period has already been returned, $r_0=p_1$. Its reach is known: it was
set when leaving candidate $p_1$, or at the present mismatch if $p_1=c$.
We have proved that $\per(w[0:l])\le l/k$ implies
$p_1\ne\bot$, $kp_1\le l\le R$, and $\per(w[0:l])=p_1$. Conversely,
if $p_1\ne\bot$ and $kp_1\le l\le R$, then the definition of reach
gives $p_1\in\Per(w[0:l])$, while $kp_1\le l$ gives $p_1\le l/k$.
Hence $\per(w[0:l])\le l/k$. The overlap shift by $p_1$ is therefore
safe in this case; otherwise
$\lfloor l/k\rfloor+1\le\per(w[0:l])$, so the restart is safe.

\emph{Preservation after the shift.}
An overlap shift preserves the self-match by \cref{lem:shifts}; a restart
sets $l=0$, making the self-match trivial. For either shift, the same
lemma shows that every candidate $r$ strictly between the old and new
candidates has
$R_w(r)<c+l\le H$, where $c,l$ are the old values. By contrast, every
$k$-HRP period $r>c$ satisfies $c+l<kr\le R_w(r)$: if the current
self-match reached $kr$, then $c<r$ would be a period of $w[0:kr]$,
whose minimum period is $r$. Hence none of the skipped candidates is a
$k$-HRP period. The old candidate itself has reach $c+l$ and, if it is
a $k$-HRP period, has just been detected. Thus both invariants hold at
the next candidate, completing the joint induction. Neither shift skips
a $k$-HRP period, and detection proceeds in increasing order.

\emph{Termination and the reach of the first period.}
If the candidate cutoff $kc>N$ is reached, no $r\ge c$ has a long
enough prefix to be a $k$-HRP period. If the frontier reaches $N$,
then $c$ is a period of $w$. For each $r>c$ with $kr\le N$,
$c$ restricts to a period of $w[0:kr]$, so its minimum period is
smaller than $r$. In both cases, all $k$-HRP periods have been recorded
if the scan has not already returned the second one.
The reach of $p_1$ is set at its first mismatch. If the scan ends
while still at $p_1$, then $kp_1\le N$ rules out the candidate cutoff,
so the frontier has reached $N$ and the final assignment sets $R=N$.

\emph{Running time.}
The potential $\Phi=(k+1)c+l$ increases by one on each successful
extension and increases across either shift. The number of count removals is at most
the number of earlier insertions. Before the second $k$-HRP period
$p_2$ is detected, $c\le p_2$. If $c<p_2$, the minimality of $p_2$ on
$w[0:kp_2]$ forces $c+l<kp_2$: reaching that frontier would make $c$ a
period of this prefix. When $c=p_2$, the procedure returns as soon as
$c+l=kp_2$. Thus $c+l\le kp_2$ throughout the successful call, and
$\Phi\le2kp_2$; hence the cost is $O(kp_2)$.

When there is no second period, consider how the loop ends.
If $N<k$, it makes no extension test. For $N\ge k$, reaching the end
gives $\Phi\le2N$, a final overlap shift gives $\Phi\le3N$, and a
final reset gives $\Phi\le3N+k$. The shift and reset bounds
use $kc\le N$ and $c+l<N$ immediately before the final shift. Since the
initial potential is $k+1$ and shifts only increase it, there are fewer
than $3N$ successful extensions. Each failed extension increases $c$
while $kc\le N$, so
there are at most $\lfloor N/k\rfloor$ failures. Without truncation the
same potential yields only $O(kN)$; \cref{ex:gs-truncation} shows that
the additional work can actually occur.

The lazy assignment to $F$ adds constant work per extension test;
it never scans the whole view $w$ before an early return.
Thus it preserves the successful-call bound $O(kp_2)$.
First positions remain valid across shifts of $c$, as explained in
\cref{app:extend-proof}. The first-position and count arrays, together
with $O(1)$ scalar variables, give the claimed workspace.
\end{proof}

\begin{example}[The role of the candidate cutoff]\label{ex:gs-truncation}
Let
$w=\mathtt A_1\cdots\mathtt A_\pi\,
\mathtt A_1\cdots\mathtt A_{\pi-1}\mathtt b$
with distinct parameters $\mathtt A_i$ and a constant $\mathtt b$.
For $\pi=8$, $|w|=16$ and $k=13$. The search begins with candidate
value $1$, which matches $14$
characters under a cyclic renaming until $\mathtt b$ meets a parameter.
It records the $k$-HRP period $p_1=1$ with reach $R=15$, advances to
candidate value $2$ while retaining the overlap, and stops because
$k\cdot2=26>|w|$.
Without this cutoff, later candidates again match almost to the end.
The truncated search makes $15$ extension tests, whereas the untruncated
one makes $95$ tests and $80$ count removals.
\end{example}

\subsection{Implementing the deletion phase}\label{sec:gs-virtual}

The overview of \PerfectDecompose{} is in
\cref{sec:delete-shorter-hrp}; \cref{sec:construction-cost} sums its costs.
It uses two different $k$-HRP searches.
\routinename{FirstTwoHRP} searches the actual suffix $w$.
The inner deletion loop instead searches the $(p,f)$-completion $W$
constructed from $X=w[0:kp]$ and its witness $f$, where $p=p_2$ is the
second $k$-HRP period of the current phase, as in \cref{lem:gs-delete}. The
witness-construction and bounded-search steps of
\PerfectDecompose{} use the following rules.

\paragraph*{Bounded search for $k$-HRP periods.}
Finding only the first $k$-HRP period below $p$ in a virtual infinite word
is simpler. Start a self-match at $(c,l)=(1,0)$ and consider only
candidates $c<p$, comparing $W[t:t+l]$ with $W[t+c:t+c+l]$.
Each call starts with a logically unset first-position array $F$ for
the source view $W[t:]$ and zero window counts. Before each test, set
$F[W[t+l]]=l$ if $W[t+l]$ is a parameter whose entry is unset.
Keep these first positions when $c$ changes within the call, just as
in \routinename{FirstTwoHRP}; a new deletion start $t$ begins a new call
and resets them logically.

Return $c$ immediately after an extension reaches
$l=(k-1)c$, because the matched prefix then has length $kc$. After a
mismatch, clear the window counts and reset to
$(c+\lfloor l/k\rfloor+1,0)$. The clear is logical: it visits only the
entries touched by the discarded window, so its cost is charged to the
preceding insertions. If no candidate remains, return $\bot$.

Maintain that each $r<\min(c,p)$ fails to be a period of
$W[t:t+kr]$. This holds initially at $c=1$. At each extension test,
$l<(k-1)c$. If a mismatch occurs at $l=0$, the
reset shifts by one. If $l>0$, let $r=\per(W[t:t+l])$. If $r\le l/k$,
\cref{cor:hrp-fixed-witness}, applied to the finite prefix $W[t:t+l]$,
gives $\per(W[t:t+kr])=r$. But $r\le l/k<c<p$, contradicting the
invariant. Hence the shift $\lfloor l/k\rfloor+1$ is at most
$\per(W[t:t+l])$ and is safe by \cref{lem:shifts}.

The mismatch at $c$ rules out period $c$ at length $c+l+1\le kc$.
Every skipped candidate $r<p$ fails to match through the old
frontier $c+l$ by the safe-shift rule. Since $c+l<kc<kr$, it is
also excluded at length $kr$. This preserves the invariant after
the reset. If an extension reaches $c+l=kc$, then $c$ is a period of
$W[t:t+kc]$. No $r<c$ is a period of this prefix, because such a
period would also hold at length $kr$, contrary to the invariant.
Thus the returned $c$ is the first eligible period. If the candidate
reaches or exceeds $p$, the invariant excludes every period below $p$
and the procedure returns $\bot$.

For the running time, $\Phi=(k+1)c+l$ increases on each successful
extension and each reset. On success at period $q$, the final value is
$2kq$. If the search fails after testing any candidates, the last
reset sends $c$ to at most $2c<2p$, since $l/k<c$, and sets $l=0$.
If there are no candidates to test, the search takes constant time.
The potential and the insertion charge
for logical clears therefore give $O(kq)$ time on success and $O(kp)$
time on failure. Each extension test reads only positions at most
$c+l<kc<kp$ relative to the current deletion start $t$.

\paragraph*{Virtual access.}
The deletion bound of \cref{lem:gs-delete} gives $t<p$, and the bounded
search requests only local positions below $kp$. Hence every request
to $W$ is at a position $0\le i<(k+1)p$. The continuation independence
in the same lemma justifies supplying these positions from the
completion of $X=w[0:kp]$, even when the actual word $w$ continues
beyond $X$.
The HRP periods below $p$ found on this completion are therefore the
same as those of the actual suffix $w[t:]$.

For $X=w[0:kp]$, scan the pairs at distance $p$ to construct its period
witness $f$. Two parameter-indexed arrays store the map and its inverse;
constants are accepted only when equal. By \cref{lem:L31}, the source part
$X[0:(k-1)p]$ contains every parameter of $X$, so these pairs determine
a permutation of $\Pa_X$. The construction costs $O(kp)$ time and
$O(1+|\Pa|)$ space.
Answer these requests by
\begin{equation}\label{eq:gs-virtual-access}
 W[i]=\begin{cases}
 w[i],&i<kp,\\
 f(w[i-p]),&kp\le i<(k+1)p.
 \end{cases}
\end{equation}
Thus only one block beyond $X$ is virtual, and every access takes
constant time. The implementation neither stores $C_W$ nor computes its
codes on demand; the code is used only in the correctness proof.
Storing it would not fit the workspace bound: for the parameter-free string
$X=(\mathtt a^{p-1}\mathtt b)^6$ with $p\ge2$, we have $\pi=1$, $k=6$,
$\per(X)=p=|X|/6$, and $C_W=W$, so even one period block of the code
occupies $\Theta(|X|)$ words.
For the search on $W[t:]$, an access at local position $j$ uses
$W[t+j]$ from \cref{eq:gs-virtual-access}. Even if the actual suffix $w$
continues beyond $kp$, positions at or beyond $kp$ are supplied by $f$.
A returned period $q<p$ updates $t\gets t+q$;
an answer $\bot$ ends the deletion phase.

\subsection{Total time and workspace}\label{sec:construction-cost}

\begin{proof}[Time and workspace for \cref{thm:gs-decomposition}]
In phase $i$, let $p^{(i)}$ be the second $k$-HRP period. The period search,
witness construction, and bounded searches cost $O(kp^{(i)})$ in total;
the successful bounded searches cost $O(k\sum q)$, and the final
unsuccessful search costs $O(kp^{(i)})$. Here
$\sum q<p^{(i)}$ by \cref{lem:gs-delete}, and virtual access is
constant-time by \cref{sec:gs-virtual}.
If phase $i+1$ exists, \cref{lem:gs-delete}(iii) makes its first
$k$-HRP period at least $p^{(i)}$, so \cref{thm:hrp-separation} gives
$p^{(i+1)}>4p^{(i)}$. For $g\ge1$ phases, $kp^{(g)}\le m$, and
$\sum_{i=1}^gkp^{(i)}<kp^{(g)}\sum_{j\ge0}4^{-j}\le\tfrac43m$.
The final call (\cref{lem:gs-two}) and the initial parameter count cost
$O(m)$. If there are no deletion phases, these are the only costs.

The construction stores a constant number of parameter-indexed arrays
and $O(1)$ scalars. Logical resets use the touched-entry mechanism of
\cref{app:array-resets}, with costs charged to preceding accesses. Thus
it uses $O(1+|\Pi|)$ words
and $O(m)$ time after one-time array initialization.
\end{proof}

\section{Future work}\label{sec:conclusion}

We leave open whether the dependence on $\pi$ can be improved within
our direct suffix-scan framework while storing only one HRP period and
its reach. Another question is the smallest threshold that guarantees
factor-four separation. The examples in \cref{rem:fixed-hrp-threshold}
fail at threshold $h$ with $\pi=h+\lceil h/2\rceil$, so $h/\pi\to2/3$
in this family of counterexamples. The threshold $k=\pi+5$ is sufficient.
Another direction is to develop
completion codes that preserve minimum periods for other
substring-consistent equivalence relations~\cite{MatsuokaAIBT16},
including order-preserving matching~\cite{KimEFHIPPT14} and
Cartesian-tree matching~\cite{ParkALP19}.

\section*{Use of generative AI}
We made substantial use of OpenAI ChatGPT and Codex and Anthropic Claude
to develop algorithmic ideas and proof arguments, explore counterexamples,
implement computational checks, review related literature, and prepare
the manuscript. The authors reviewed and verified the arguments and
references and take full responsibility for the content of the paper.

\bibliography{references}

\end{document}